\PassOptionsToPackage{hyphens}{url}
\RequirePackage{iftex}
\ifPDFTeX\else
\makeatletter
\newcommand{\jp@select@sf}{\setsansfont{texgyreheros}[Extension=.otf,UprightFont=*-regular,BoldFont=*-bold,ItalicFont=*-italic,BoldItalicFont=*-bolditalic,Scale=0.833]}
\newcommand{\jp@select@tt}{\setmonofont{DejaVuSansMono}[Extension=.ttf,BoldFont=*-Bold,ItalicFont=*-Oblique,BoldItalicFont=*-BoldOblique,Scale=0.833]}
\makeatother
\fi
\documentclass[camera,letterpaper,nomarginnotes,nonarrowgutter]{jpaper}

\usepackage[nospace]{cite}

\usepackage{amssymb}
\usepackage{balance}
\usepackage{xspace}
\usepackage{array}
\usepackage{textcomp}
\usepackage{makecell}
\usepackage[most]{tcolorbox}
\usepackage{fancyhdr}
\usepackage{hyperref}
\hypersetup{unicode=true,pdfstartview={FitH},colorlinks=true,citecolor=blue,filecolor=blue,linkcolor=black,urlcolor=black,
  pdftitle={BitAcc: An End-to-End High-Performance Processing-Near-Memory BitNet Decoding Accelerator},
  pdfauthor={Zhihao Zhou; Shengzhe Lyu; Haocong Luo; Zhiheng Yue; Onur Mutlu}}

\graphicspath{{./}}
\ifdefined\pdfgentounicode
  \IfFileExists{glyphtounicode.tex}{\input{glyphtounicode}}{}
\fi
\newcommand{\colfigwidth}{\linewidth}   %
\newcommand{\coltabwidth}{\columnwidth} %
\newcommand{\widecolfig}{\colfigwidth}       %
\newcommand{\bankpewidth}{\colfigwidth}      %
\newcommand{\tabfont}{\footnotesize}       %
\newenvironment{acks}{\section*{Acknowledgments}}{}
\newtcolorbox{keyobs}{colback=black!5,colframe=black!75,boxrule=0.8pt,arc=2pt,left=4pt,right=4pt,top=3pt,bottom=3pt,boxsep=0pt,before skip=5pt,after skip=5pt}
\newcommand{\sys}{BitAcc\xspace}
\newcommand{\ie}{i.e.,\xspace}
\newcommand{\eg}{e.g.,\xspace}
\newcommand{\head}[1]{\textbf{#1}}                 %
\newcommand{\secref}[1]{\S\ref{#1}}
\newcommand{\figref}[1]{Fig.~\ref{#1}}
\newcommand{\tabref}[1]{Table~\ref{#1}}

\newcommand{\x}{$\times$\xspace}
\newcommand{\stepnum}[1]{%
  \tikz[baseline=(n.base)]{\node[circle,fill=black,text=white,minimum size=1.85ex,inner sep=0pt,
  font=\fontsize{8}{8}\selectfont\bfseries] (n) {#1};}}
\tikzset{callout/.style={circle,fill=black,text=white,inner sep=0pt,minimum size=1.9ex,
  font=\fontsize{7}{7}\selectfont\bfseries\sffamily,draw=white,line width=0.4pt}}

\newif\iftodo \todotrue

\begin{document}
\title{\sys: An End-to-End High-Performance\\ Processing-Near-Memory \underline{Bit}Net Decoding \underline{Acc}elerator}
\newcommand{\ausep}{\hspace{0.5em}}
\author{
  Zhihao Zhou$^{1,2}$ \ausep
  Shengzhe Lyu$^{3}$ \ausep
  Haocong Luo$^{4}$ \ausep
  Zhiheng Yue$^{4}$ \ausep
  Onur Mutlu$^{4,5}$ \vspace{0.25em} \\
  \normalsize{$^1$Nanyang Technological University \ausep $^2$Technical University of Munich \ausep $^3$City University of Hong Kong} \\
  \normalsize{$^4$ETH Z{\"u}rich \ausep $^5$New York University}
}
\maketitle

\begin{abstract}
Ternary large language models (LLMs), such as BitNet b1.58, constrain the weights of all linear projections in the decoder blocks to $\{-1,0,+1\}$, which makes them attractive for inference on the user's own machine, where requests are served one at a time (\ie batch size one). Unfortunately, autoregressive decoding of a ternary LLM is limited by data movement: to generate each token, the system transfers all projection weights and a growing key-value (KV) cache from DRAM to the processor, and uses each transferred weight only once. Prior ternary inference engines and accelerators make the arithmetic cheap but do not reduce this data movement, and prior processing-in-memory architectures target non-ternary LLMs with multiply-accumulate units next to the DRAM banks, which a ternary weight does not need. Our goal in this work is to accelerate batch-size-one decoding of ternary LLMs by significantly reducing off-chip data movement. We propose \sys, a new highly-parallel, scalable, and reloadable hierarchical processing-near-memory architecture on a DDR5 memory module that overcomes the limited off-chip memory bandwidth. \sys leverages the key observation that a ternary projection splits into an activation-dependent part that is small and identical for all DRAM banks, and a weight-dependent part that is large and needs no multiplier. \sys executes the weight-dependent part and attention in bank-level processing engines (PEs) next to the DRAM banks that store the weights and the KV cache, and the activation-dependent part once, in a DIMM-level PE that all banks share. By doing so, only small prepared activations, partial results, and attention scores move between the two levels. A head-to-bank mapping produces the query, key, and value of each attention head in the banks that store its KV cache, and a pipelined schedule overlaps the transfers between the two levels with bank-level computation. We implement both PEs in RTL and evaluate \sys using a Ramulator~2.0-based cycle-level simulator across twelve BitNet model configurations (125M to 100B parameters) and seven context lengths (32 to 2048 tokens). Our evaluation shows that \sys (i)~improves decoding throughput by 3.14\x, 3.18\x, and 10.87\x on average (geometric mean) over three state-of-the-art inference engines (BitNet.cpp, T-MAC, and llama.cpp) on an Apple M2 Ultra with 800~GB/s of memory bandwidth at a 128-token KV history, and for the same models exceeds by 5.1--17.3\x the theoretical throughput of any processor that reads the weights from the same DDR5 rank, (ii)~scales with the memory it is built on: its throughput improves by 3.85\x from one to eight DRAM chips and by 3.35\x from 4 to 32 bank-level PEs per chip, and (iii)~reduces the time that decoding waits for off-chip data movement by 103\x on average (up to 524\x), from 91\% to 9\% of the decoding time, compared to the same design without processing-near-memory. The bank-level PEs occupy 32.95\% of the area of a 16-Gb DDR5 die. \sys's simulation infrastructure is openly and freely available at \url{https://github.com/Jihochau/bitacc_release}.
\end{abstract}

\section{Introduction}
\label{sec:introduction}

\begin{figure*}[t]
\centering
\includegraphics[width=0.98\textwidth]{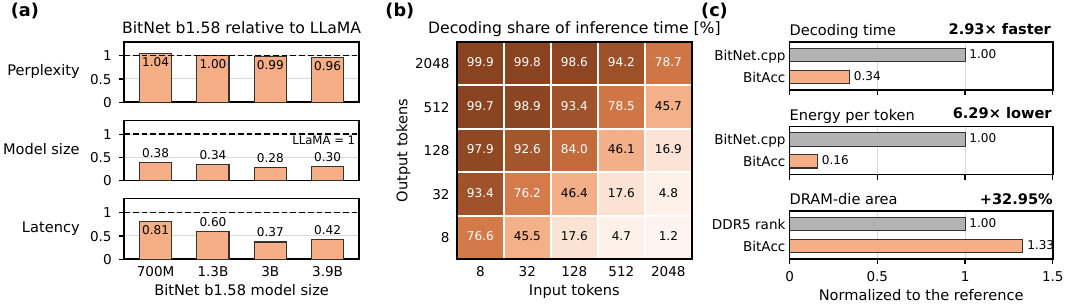}
\caption{(a) BitNet b1.58 versus LLaMA~\cite{ma2024bitnet}. (b) Share of decoding in inference time. (c) \sys versus its references (geometric means).}
\label{fig:intro_overview}
\end{figure*}

Large language models (LLMs) are increasingly deployed on the user's own machine for latency, privacy, and cost reasons~\cite{wei2025tmac,oh2025tsar,wang2025bitnetcpp}. Such \emph{host-local} inference serves one request at a time (\ie batch size one) within the memory capacity, memory bandwidth, and power budget of a client or workstation system. Many works reduce the cost of LLM inference by quantizing weights to a few bits~\cite{jacob2018quantization,dettmers2022llmint8,frantar2023gptq,lin2024awq,courbariaux2015binaryconnect,rastegari2016xnornet,li2016twn}. Ternary LLMs, such as BitNet b1.58~\cite{wang2023bitnet,ma2024bitnet}, constrain the weights of all linear projections in the decoder blocks to $\{-1,0,+1\}$ while keeping activations at higher precision. As \figref{fig:intro_overview}(a) shows, BitNet b1.58 achieves 0.96--1.04\x the perplexity of full-precision LLaMA baselines with a 0.28--0.38\x memory footprint~\cite{ma2024bitnet}.

\head{Motivation.} LLM inference consists of a \emph{prefill} phase that processes the prompt and an autoregressive \emph{decoding} phase that generates one token per iteration. Decoding dominates inference time: it accounts for 76.2--84.0\% of the execution time when the input and the output are equally long (8--2048 tokens each, \figref{fig:intro_overview}(b)). At batch size one, decoding is limited by data movement rather than by computation, for two reasons. First, generating each token reads all projection weights of the model and uses each fetched weight exactly once. Second, each token attends to the KV cache of all preceding tokens. Our profiling of four BitNet b1.58 checkpoints shows that decoding transfers 1.07--2.13~GB between DRAM and the processor per generated token and operates 4.3--10.2\x below the roofline ridge point (\secref{sec:motivation_profiling}). This is an instance of the data movement bottleneck that limits many data-intensive workloads~\cite{mutlu2013memoryscaling,mutlu2014research,boroumand2018google,mutlu2019processing,ghose2019pimworkload,Mutlu2019PracticalPIM,oliveira2021damov,mutlu2021intelligent,mutlu2022primer,mutlu2025memorycentric}.

For ternary LLMs, prior works address this bottleneck only partially (\secref{sec:motivation_prior}). Ternary inference engines and accelerators (\eg BitNet.cpp~\cite{wang2025bitnetcpp}, T-MAC~\cite{wei2025tmac}, TENET~\cite{huang2025tenet}) make ternary arithmetic cheap, but the weights and the KV cache still cross the off-chip memory channel. Processing-in-memory (PIM) architectures~\cite{mutlu2022primer,Mutlu2019PracticalPIM,ahn2015tesseract,ahn2015pei,boroumand2018google,boroumand2019conda,boroumand2021googleedge,hsieh2016tom,hsieh2016impica,kim2018grim,singh2020nero,fernandez2020natsa,giannoula2021syncron,giannoula2022sparsep,gomezluna2022prim,gomezluna2023mlpim,oliveira2022nnpim,devaux2019upmem,chen2023simplepim,rhyner2024pimopt,hyun2024pathfinding,lee2021commercialpim,kwon2021fimdram,kim2022aquabolt,he2020newton,lee2022aim,niu2022hybridbonding,gomezluna2021cut} place computation next to the DRAM banks, and several of them accelerate LLM inference~\cite{lee2021commercialpim,lee2022aim,park2024attacc,heo2024neupims,seo2024ianus,he2025papi,seo2025facil,chen2026p3llm,kim2023samsungpnm,kim2024aimx}, but with multiply--accumulate (MAC) units designed for full-precision or multi-bit weights. To our knowledge, no prior DRAM-based PIM architecture is designed for ternary LLMs.

\head{Our goal} is to accelerate batch-size-one decoding of ternary LLMs by significantly reducing off-chip data movement, with near-bank logic that matches the arithmetic each kernel requires. To this end, we propose \sys, which leverages the following \textbf{key observation}:

\begin{keyobs}
In batch-size-one decoding of a ternary LLM, the part of a projection that depends on the \emph{activations} is small and \emph{identical} for all DRAM banks, whereas the part that depends on the \emph{weights} is large and needs \emph{no} multiplier.
\end{keyobs}

\head{Key Idea.} \sys executes the weight-dependent part and attention next to the DRAM banks that store the weights and the KV cache, and the activation-dependent part \emph{once}, outside the DRAM chips. By doing so, only small prepared activations, partial results, and attention scores move between the banks and the logic outside the DRAM chips.

\head{Challenges.} Realizing this idea in a DRAM module raises three challenges. First, the activation-dependent part needs the whole activation vector (for RMSNorm and per-token quantization), which no single bank holds, and its result must reach every bank of every chip. Second, the only path between logic outside the DRAM chips and the banks is the rank's data bus, whose bandwidth limits decoding in the first place, so broadcasting prepared activations and collecting partial results can stall the banks. Third, attention needs the query, key, and value of each head in the banks that store that head's KV cache, whereas a projection partitioned by output rows spreads its outputs across all banks.

\head{Mechanism.} \sys is a hierarchical processing-near-memory (PnM) architecture on a DDR5 dual in-line memory module (DIMM) that addresses these challenges with four co-designed components. (i)~Each DRAM bank has a \emph{bank-level processing engine (PE)} with a multiplier-free ternary datapath, which consumes 128 bits of 2-bit weights per cycle directly from the bank, and a high-precision (BF16) datapath for attention. (ii)~A single \emph{DIMM-level PE} prepares the activations once for all banks, shares them among the projections that have the same input, reduces the banks' partial results, and executes softmax and the other nonlinear operations. (iii)~A \emph{head-to-bank mapping} assigns each attention head to one bank position, in waves when a model has more heads than a chip has banks, and stripes it across the chips of the rank, so that the query, key, and value of a head are produced in the banks that store its KV cache. (iv)~A \emph{pipelined schedule} overlaps the two PE levels: the DIMM-level PE prepares and broadcasts the next activations while the banks compute, and attention scores are transferred and reduced in chunks while the banks compute the next chunk. \sys is complementary to prior ternary inference engines and accelerators: it does not propose a new ternary arithmetic kernel, but a near-memory microarchitecture in which such a kernel executes next to its operands. \sys's bank-level PE adopts the multiplier-free arithmetic of prior work~\cite{wang2025bitnetcpp,huang2025tenet}.

\head{Key Results.} We implement both PEs in synthesizable Verilog, synthesize them with ASAP7~\cite{clark2016asap7}, and evaluate \sys with a cycle-level model built on Ramulator~2.0~\cite{luo2023ramulator2,ramulator2github,bostanci2026cleaning} for a DDR5-3200 rank with eight chips and 256 bank-level PEs, across twelve BitNet model configurations (125M to 100B parameters) and KV histories of 32--2048 tokens. At a 128-token history, \sys improves decoding throughput by 3.14\x, 3.18\x, and 10.87\x on geometric mean over BitNet.cpp~\cite{wang2025bitnetcpp,wang2024bitnetinfra}, T-MAC~\cite{wei2025tmac}, and llama.cpp~\cite{gerganov2023llamacpp} on an Apple M2 Ultra, respectively, for the configurations that these engines report, although the M2 Ultra provides 800~GB/s of memory bandwidth to a 24-core CPU and \sys is a single DDR5 DIMM with a 25.6-GB/s channel. Across all 84 model--context configurations, \sys improves throughput by 2.93\x over BitNet.cpp (3.77\x at 32 tokens, 1.69\x at 2048 tokens). \sys also exceeds the theoretical upper bound of its own DDR5 rank by 5.1--17.3\x. Decoding waits for off-chip data movement for 91\% of its time without PnM and for only 9\% in \sys. Sharing the prepared activations among the projections that have the same input reduces the table tiles per token by 25.0--43.6\%, and the pipelined schedule improves throughput by 1.16\x{} on geometric mean, mostly by hiding their broadcast; \sys's throughput improves by 3.85\x{} from one to eight DRAM chips and by 3.35\x{} from 4 to 32 bank-level PEs per chip. \sys reduces energy per token to 15.90\% of that of BitNet.cpp (geometric mean of the three configurations with published energy), and its 256 bank-level PEs occupy 32.95\% of the area of eight 16-Gb DDR5 dies.

This paper makes the following contributions:
\begin{itemize}
\item We observe that a ternary projection splits into an activation-dependent part that is small and shared by all banks, and a weight-dependent part that is large and multiplier-free.
\item We propose \sys, to our knowledge the first DRAM-based PnM architecture designed for ternary LLMs. \sys executes the weight- and KV-proportional work in bank-level PEs and the activation-proportional work once in a shared DIMM-level PE, which shares the prepared activations among the projections that have the same input.
\item We co-design \sys's data mapping and schedule with this split: a head-to-bank mapping that produces the query, key, and value of each head in the banks that store its KV cache, and a pipelined schedule that overlaps the broadcast of prepared activations and the transfer of attention scores with bank-level computation.
\item We implement both PEs in RTL and show, across twelve model configurations and seven context lengths, that \sys relieves the pressure on the off-chip memory channel, exceeds the theoretical upper bound of its own DDR5 rank, and scales with the number of DRAM chips and bank-level PEs. The remaining decoding time is spent in the PEs, and the DIMM-level PE, which is built in a logic process, can be scaled independently of the DRAM chips.
\end{itemize}

\section{Background}
\label{sec:background}

\subsection{DRAM Organization and Processing-in-Memory}
\label{sec:background_dram}

\head{DRAM organization.} A memory controller communicates with a DRAM \emph{channel} over a command/address bus and a data bus. A channel contains one or more \emph{ranks}; a rank is a group of DRAM chips that operate in lockstep. For example, a DDR5 DIMM has two independent 32-bit subchannels, and a single-rank DIMM with eight x8 chips places four of them on each subchannel~\cite{micron2019ddr5}. Each chip contains multiple \emph{banks} (32 in the DDR5 organizations we model, \ie 8 bank groups of 4 banks) that can be accessed largely independently. A bank is a two-dimensional array of cells organized into rows and columns. To access data, the memory controller first activates a row (ACT), which latches the row's content into the bank's sense amplifiers, then issues column read (RD) or write (WR) commands, and finally precharges the bank (PRE). The memory controller must obey timing constraints between these commands, and it periodically refreshes the cells~\cite{jedec2020ddr5,liu2012raidr,kim2012salp,lee2013tldram,lee2015aldram,chang2016latency,chang2016lisa,hassan2019crow,luo2020clrdram,kim2014flipping,hassan2024smd}; our evaluation models both (\secref{sec:methodology}). A DDR5 chip uses a 16$n$-prefetch organization: a column access moves 128~bits between the bank and the chip's I/O circuitry, which serializes them over the chip's eight data pins~\cite{micron2019ddr5,rooney2019ddr5,jedec2020ddr5}.

\head{Off-chip versus in-chip bandwidth.} All banks of all chips in a rank share one off-chip channel, so the rate at which a processor can read data is bounded by the channel (\eg 25.6~GB/s for a DDR5-3200 DIMM), independent of the number of banks. In contrast, every bank can deliver data from its own row buffer to logic placed next to it. Processing-in-memory (PIM) exploits this property to alleviate the data movement bottleneck~\cite{mutlu2013memoryscaling,mutlu2014research,boroumand2018google,mutlu2019processing,ghose2019pimworkload,Mutlu2019PracticalPIM,oliveira2021damov,mutlu2021intelligent,mutlu2022primer,mutlu2025memorycentric}. PIM has two main approaches~\cite{mutlu2022primer,ghose2019pimworkload}. \emph{Processing-using-memory (PuM)} uses the analog operating principles of the memory cells themselves to perform computation, \eg bulk copy and bitwise operations in DRAM~\cite{seshadri2013rowclone,seshadri2017ambit,hajinazar2021simdram,li2017drisa,deng2018dracc,gao2019computedram,olgun2022pidram,ferreira2022pluto,yuksel2024functionally,yuksel2024simultaneous,oliveira2024mimdram,gao2022fracdram,oliveira2025proteus,mutlu2024pud} and in other memory technologies~\cite{li2016pinatubo,shafiee2016isaac,chi2016prime,park2022flashcosmos}. \emph{Processing-near-memory (PnM)} adds logic close to the memory arrays, \eg a small processing unit per bank (or per group of banks), and keeps operands in the memory chip~\cite{Mutlu2019PracticalPIM,ahn2015tesseract,ahn2015pei,boroumand2018google,boroumand2019conda,boroumand2021googleedge,hsieh2016tom,hsieh2016impica,kim2018grim,singh2020nero,fernandez2020natsa,giannoula2021syncron,giannoula2022sparsep,gomezluna2022prim,gomezluna2023mlpim,oliveira2022nnpim,devaux2019upmem,chen2023simplepim,rhyner2024pimopt,hyun2024pathfinding,gomezluna2021cut,item2023transpimlib,lee2021commercialpim,kwon2021fimdram,kim2022aquabolt,he2020newton,lee2022aim,niu2022hybridbonding,kwon2019tensordimm,ke2022axdimm}. \sys is a PnM architecture. Because DRAM processes are optimized for cell density rather than logic, near-bank logic is costly: prior work estimates roughly a 10\x density penalty relative to a logic process of the same feature size~\cite{park2024attacc}. Near-bank units must therefore be simple.

\subsection{BitNet b1.58 Inference}
\label{sec:background_bitnet}

We focus on BitNet b1.58~\cite{ma2024bitnet}, a decoder-only Transformer~\cite{vaswani2017attention,brown2020gpt3,touvron2023llama} in which every learned linear projection inside the decoder blocks is a \emph{BitLinear} layer.

\head{Numerical formats.} A BitLinear layer has ternary weights, $w\in\{-1,0,+1\}$, and quantizes its \emph{input} activations to 8-bit integers with a per-token scale; its output is rescaled (dequantized) with the weight and activation scales~\cite{ma2024bitnet}. All other tensors, including the residual stream, the query, key, and value vectors, the KV cache, the attention scores, and the inputs and outputs of normalization and nonlinear functions, are high-precision. Throughout this paper, we use 2 bits to store each ternary weight and BF16 (16 bits) for all high-precision tensors, including the KV cache. The quality numbers in \figref{fig:intro_overview}(a) are those reported for this weight and activation format~\cite{ma2024bitnet}.

\head{Decoder block.} \figref{fig:data_flow} (in \secref{sec:impl_dataflow}) shows the operations of one decoder block. The attention sublayer applies RMSNorm~\cite{zhang2019rmsnorm} to its input and computes the query, key, and value vectors with three BitLinear projections ($W_Q$, $W_K$, $W_V$). It applies rotary position embeddings (RoPE)~\cite{su2024roformer} to the query and the key, appends the new key and value to the layer's KV cache, computes attention scores between the query and all cached keys, applies softmax, and computes the context vector as the probability-weighted sum of the cached values. A fourth BitLinear projection ($W_O$) produces the sublayer output, which is added to the residual stream. The feed-forward (FFN) sublayer applies RMSNorm, two BitLinear projections ($W_{\mathrm{gate}}$, $W_{\mathrm{up}}$) combined by a gated SiLU (SwiGLU)~\cite{shazeer2020glu}, and a final BitLinear projection ($W_{\mathrm{down}}$).

\head{Prefill and decoding.} Inference has two phases. \emph{Prefill} processes all prompt tokens and builds the initial KV cache. \emph{Decoding} generates one token per iteration: the current token's embedding passes through all decoder blocks, the language-model (LM) head maps the final hidden state to logits, and a sampler selects the next token, which becomes the input of the next iteration. The KV cache avoids recomputing the keys and values of earlier tokens at the cost of memory that grows with the context~\cite{pope2023scaling,kwon2023pagedattention}. In a decoding iteration at batch size one, a decoder block thus executes two kinds of kernels: (i)~seven ternary matrix--vector multiplications (the BitLinear projections), whose operands are a ternary matrix and one activation vector, and (ii)~attention over the KV cache, whose operands are \emph{all} high-precision.

\subsection{Multiplier-Free Ternary Projection}
\label{sec:background_lut}

A product of a ternary weight and an activation $x$ is $-x$, $0$, or $+x$. A ternary matrix--vector multiplication therefore needs no multiplier: for every output element, a unit selects, negates, or skips each input activation according to the corresponding weight and accumulates the results. This is the premise of BitNet, whose projections replace multiply--accumulate operations with additions~\cite{wang2023bitnet,ma2024bitnet}; an addition costs far less energy and area than a multiplication~\cite{horowitz2014computing}. Prior works realize this accumulation in different ways, \eg with direct sign selection or by processing several weights at a time through a small lookup table~\cite{park2024lutgemm,wei2025tmac,wang2025bitnetcpp,mo2025luttensorcore,huang2025tenet}. One realization handles the activations in pairs, as BitNet.cpp's TL1 kernel does~\cite{wang2025bitnetcpp}: for each output element, the pair of ternary weights $(w_{2i}, w_{2i+1})$ (4 bits) selects the precomputed value of $w_{2i}x_{2i}+w_{2i+1}x_{2i+1}$, and an adder tree accumulates the selected values across pairs. This halves the number of values that the adder tree accumulates. Because the nine possible values of a pair are symmetric around zero, it suffices to prepare four of them, $x_{2i}$, $x_{2i+1}$, $x_{2i}+x_{2i+1}$, and $x_{2i}-x_{2i+1}$, and to obtain the others by sign inversion or zero gating, a symmetry that BitNet.cpp's TL2 kernel and TENET's ternary processing element also exploit~\cite{wang2025bitnetcpp,huang2025tenet}. In all of these realizations, the prepared activations depend \emph{only} on the activation vector, so one set serves all output elements of a projection.

\begin{figure}[t]
    \centering
    \includegraphics[width=\widecolfig]{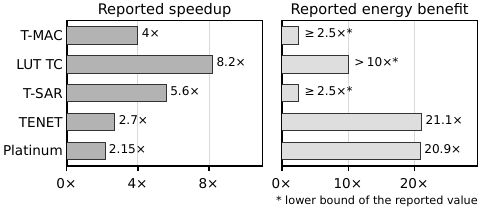}
    \caption{Benefits of multiplier-free execution of low-bit and ternary models reported by prior works, each relative to its own baseline.}
    \label{fig:why_lut}
\end{figure}

\figref{fig:why_lut} summarizes the benefits that prior works report for multiplier-free execution of low-bit and ternary LLMs on CPUs, tensor cores, and ASICs: speedups of 2.15--8.2\x and energy-efficiency improvements of 2.5--21.1\x, each relative to that work's own baseline~\cite{wei2025tmac,mo2025luttensorcore,oh2025tsar,huang2025tenet,shan2026platinum}. These results are obtained in different settings and are not directly comparable, but they consistently show that ternary projections do not need weight dequantization or multiplier-heavy MAC datapaths.
\section{Motivation \& Goal}
\label{sec:motivation}

\subsection{Ternary LLM Decoding Is Limited by Data Movement}
\label{sec:motivation_profiling}

In a decoding iteration at batch size one, every BitLinear projection multiplies its \emph{entire} weight matrix with a single activation vector. The iteration therefore reads every projection weight of the model exactly once (0.026~GB for the 125M and 25.0~GB for the 100B configuration, at 2 bits per weight), in addition to the keys and values of all preceding tokens in every layer.

\begin{figure}[t]
  \centering
  \includegraphics[width=\colfigwidth]{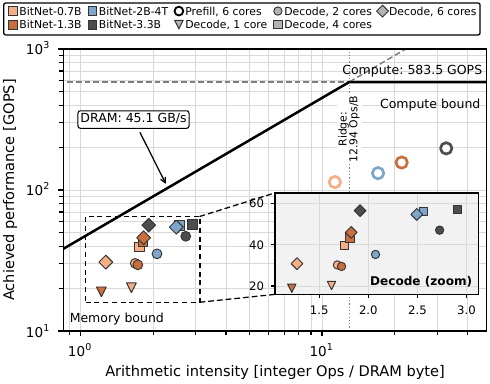}
  \caption{Roofline analysis of BitNet b1.58 prefill and decoding.}
  \label{fig:bitacc_roofline}
\end{figure}

\begin{figure}[t]
  \centering
  \includegraphics[width=\colfigwidth]{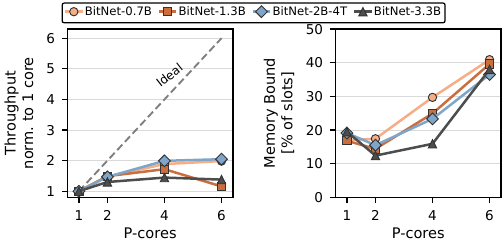}
  \caption{Thread scaling of BitNet b1.58 decoding.}
  \label{fig:bitacc_thread_memory}
\end{figure}

To quantify this behavior, we profile BitNet.cpp~\cite{wang2025bitnetcpp} (I2\_S kernel) with Intel VTune~\cite{IntelVTuneMetrics} on an Intel Core i9-12900H, for three community BitNet b1.58 checkpoints~\cite{onebitllm2024checkpoints} and BitNet-b1.58-2B-4T~\cite{ma2025bitnet2b4t}. Each run processes a 2048-token prompt and generates 128 tokens at batch size one on six performance cores. \figref{fig:bitacc_roofline} places prefill and decoding on a roofline~\cite{williams2009roofline} built from the measured 45.1~GB/s DRAM bandwidth and a 583.5-GOPS compute reference (ridge point: 12.94 operations per byte). \figref{fig:bitacc_thread_memory} shows decoding throughput and memory-bound pipeline slots~\cite{Yasin2014TopDown} as the number of performance cores increases.

We make three observations. First, decoding is memory-bound for all four models: it achieves 1.27--3.03 operations per byte (4.3--10.2\x below the ridge point) and only 5.3--14.6\% of the compute reference, whereas prefill achieves 11.30--32.63 operations per byte and is mostly compute-bound. Second, decoding transfers 1.07--2.13~GB between DRAM and the processor per generated token, whereas prefill transfers only 0.11--0.24~GB per prompt token, because it reuses each fetched weight across the prompt tokens that it processes together. Third, adding cores does not help: six cores provide only 1.16--2.05\x the single-core throughput, and two models slow down from four to six cores, while the fraction of memory-bound pipeline slots rises to 36.5--40.9\%. We conclude that batch-size-one decoding of ternary LLMs is limited by the movement of weights and KV-cache entries, not by arithmetic throughput.

\subsection{Limitations of Prior Approaches}
\label{sec:motivation_prior}

\tabref{tab:pim_compare} classifies prior approaches by their projection datapath and by which operands are local to the compute units.

\begin{table}[t]
\centering
\caption{\sys versus prior approaches. Local operands: operands stored next to the compute units. W: projection weights. KV: KV cache. $^\dagger$Except for TerEffic's fully on-chip design~\cite{yin2025tereffic}, which keeps all weights on chip across multiple FPGAs.}
\label{tab:pim_compare}
\tabfont
\setlength{\tabcolsep}{2.5pt}
\renewcommand{\arraystretch}{1.15}
\resizebox{\coltabwidth}{!}{%
\begin{tabular}{lccc}
\toprule
\textbf{Approach} & \makecell{\textbf{Projection}\\\textbf{datapath}} & \makecell{\textbf{Local}\\\textbf{operands}} & \makecell{\textbf{Reloadable}\\\textbf{weights}} \\
\midrule
\makecell[l]{Ternary/low-bit kernels on CPU, GPU, FPGA, ASIC\\\cite{wei2025tmac,wang2025bitnetcpp,mo2025luttensorcore,oh2025tsar,huang2025tenet,qiao2026tellme,yin2025tereffic}} & Ternary/low-bit & None$^\dagger$ & Yes \\
\makecell[l]{PIM for attention\\\cite{park2024attacc,heo2024neupims,he2025papi}} & On xPU & KV & Yes \\
\makecell[l]{PIM for projections (and attention)\\\cite{lee2021commercialpim,lee2022aim,wu2024pimgpt,seo2024ianus,seo2025facil,chen2026p3llm}} & FP/INT MAC & W (+KV) & Yes \\
\makecell[l]{LUT-based PIM\\\cite{li2024pimdl,hong2026localut,jang2025pimpal,tian2026palute}} & Multi-bit LUT & W (+KV~\cite{tian2026palute}) & Yes \\
\makecell[l]{Processing-using-DRAM for low-bit LLMs\\\cite{kubo2025mvdram}} & Bit-serial in cells & W & Yes \\
\makecell[l]{Analog and ROM-based PIM for 1-bit LLMs\\\cite{malekar2025pimllm,zhang2026bitrom,guan2026tom}} & Binary/ternary & W & Limited/No \\
\midrule
\textbf{\sys (this work)} & \textbf{Multiplier-free} & \textbf{W + KV} & \textbf{Yes} \\
\bottomrule
\end{tabular}%
}
\end{table}

\head{Ternary kernels and accelerators.} These works~\cite{wei2025tmac,wang2025bitnetcpp,mo2025luttensorcore,oh2025tsar,huang2025tenet,qiao2026tellme,yin2025tereffic} make ternary arithmetic cheap, but they fetch the weights and the KV cache from a memory that is separate from the compute units, except for designs that keep all weights in on-chip memory and scale out across multiple FPGAs to provide the capacity~\cite{yin2025tereffic}.

\head{PIM architectures for LLMs.} These architectures place MAC units next to the DRAM banks. Designs for batched datacenter inference~\cite{park2024attacc,heo2024neupims,he2025papi} execute attention in PIM and the fully-connected (FC) layers on an xPU, which reuses each weight across the batch. Other designs~\cite{lee2021commercialpim,lee2022aim,wu2024pimgpt,seo2024ianus,seo2025facil,chen2026p3llm} also execute the FC layers of decoding in PIM, as matrix--vector multiplications. Their near-bank units are floating-point or multi-bit integer MAC units: P$^3$-LLM reports that replacing the high-precision units of commercial DRAM-PIM~\cite{lee2021commercialpim,lee2022aim} with low-precision units for hybrid numerical formats yields a 4.9\x{} average decoding speedup over HBM-PIM~\cite{chen2026p3llm}. A ternary projection needs neither: its weight is 2 bits wide and its operation is a selection followed by an addition. Attention, in contrast, multiplies high-precision operands and needs a MAC datapath in any design.

\head{Other PIM designs.} Table-based PIM~\cite{li2024pimdl,hong2026localut,jang2025pimpal,tian2026palute} targets multi-bit (\eg 4-bit or centroid-based) operands; among these designs, PALUTE~\cite{tian2026palute} also stores the KV cache in its memory. MVDRAM~\cite{kubo2025mvdram} executes the matrix--vector multiplications of 2- and 4-bit models with the cells of unmodified DRAM, but not attention. Analog and ROM-based designs~\cite{malekar2025pimllm,zhang2026bitrom,guan2026tom} either execute attention outside the memory~\cite{malekar2025pimllm} or fix the base model at fabrication time~\cite{zhang2026bitrom,guan2026tom}.

\subsection{Our Goal}
\label{sec:motivation_goal}

To accelerate batch-size-one decoding of ternary LLMs by significantly reducing off-chip data movement, a design needs to (i)~consume ternary weights next to the banks that store them, with logic as simple as ternary arithmetic permits, (ii)~execute attention next to the banks that store the KV cache, (iii)~scale its compute throughput with the number of banks and chips, and (iv)~keep weights in ordinary DRAM cells so that any model that fits can be loaded. We target host-local inference on client and workstation systems whose main memory uses DDR5 DIMMs.
\section{\sys: Key Ideas and Overview}
\label{sec:bitacc}

\subsection{Splitting a Ternary Projection Across Two Levels}
\label{sec:bitacc_split}

A BitLinear projection with input dimension $H$ and output dimension $M$ consists of two parts with very different properties.

\head{Activation-dependent part.} This part normalizes and quantizes the $H$ input activations and prepares them for accumulation. It (i)~performs $O(H)$ work, (ii)~reads \emph{no} weights, (iii)~produces a result that is \emph{identical} for all $M$ output elements, and (iv)~involves high-precision arithmetic (a sum of squares, a reciprocal square root, a scale).

\head{Weight-dependent part.} This part computes the $M$ output elements from the prepared activations and the $M\times H$ ternary weights. It (i)~performs $O(M\cdot H)$ selections and additions, (ii)~reads every weight of the projection exactly once, (iii)~is independent across output elements, and (iv)~needs only multiplexers, sign and zero control, and adders.

This asymmetry determines where each part executes, because logic in a DRAM process is slow and expensive: it is about 10\x{} less dense than in a logic process (\secref{sec:background_dram}), and \sys's bank-level PEs run at only 200~MHz (\secref{sec:impl_bank}). The weight-dependent part executes next to the DRAM banks: it is the part that moves data, it parallelizes across banks, and its operations suit a DRAM process. The activation-dependent part executes \emph{once}, outside the DRAM chips, in a logic process: replicating it in every bank would place the same high-precision logic 256 times in the slow DRAM process, whereas a single copy in a logic process runs at 666~MHz, and the entire DIMM-level PE occupies 0.14~mm$^2$ (\secref{sec:eval_area}). This shared unit only sends $O(H)$ prepared activations per projection to the banks: per decoding iteration, this is 14--138\x{} less data than the weights that stay inside the DRAM chips across the evaluated configurations, although every chip receives its own copy ($H$ is 768--8192, and a projection has up to $8192\times45568$ weights).

The multiplier-free accumulation can be realized in several ways (\secref{sec:background_lut}). \sys prepares, for each pair of activations, the four values that a pair of ternary weights can select, which halves the number of values that each bank accumulates. We call the unit of prepared activations that is sent to the banks a \emph{table tile}.

\subsection{Attention Needs a High-Precision Datapath}
\label{sec:bitacc_attention}

Ternary quantization does not simplify attention: in BitNet b1.58, the query, the cached keys and values, the scores, and the context are all high-precision (\secref{sec:background_bitnet}), and the KV cache grows with every token. \sys therefore places a \emph{second}, high-precision (BF16) datapath in each bank-level PE and stores the KV cache in the same banks as the weights. The two datapaths share the bank's 128-bit I/O path, the buffers, and the control logic. Co-locating them also removes a transfer: the query, key, and value vectors are produced by the ternary datapath in the bank that stores the corresponding KV entries.

\subsection{Overview}
\label{sec:bitacc_overview}

\begin{figure}[t]
    \centering
    \includegraphics[width=\colfigwidth]{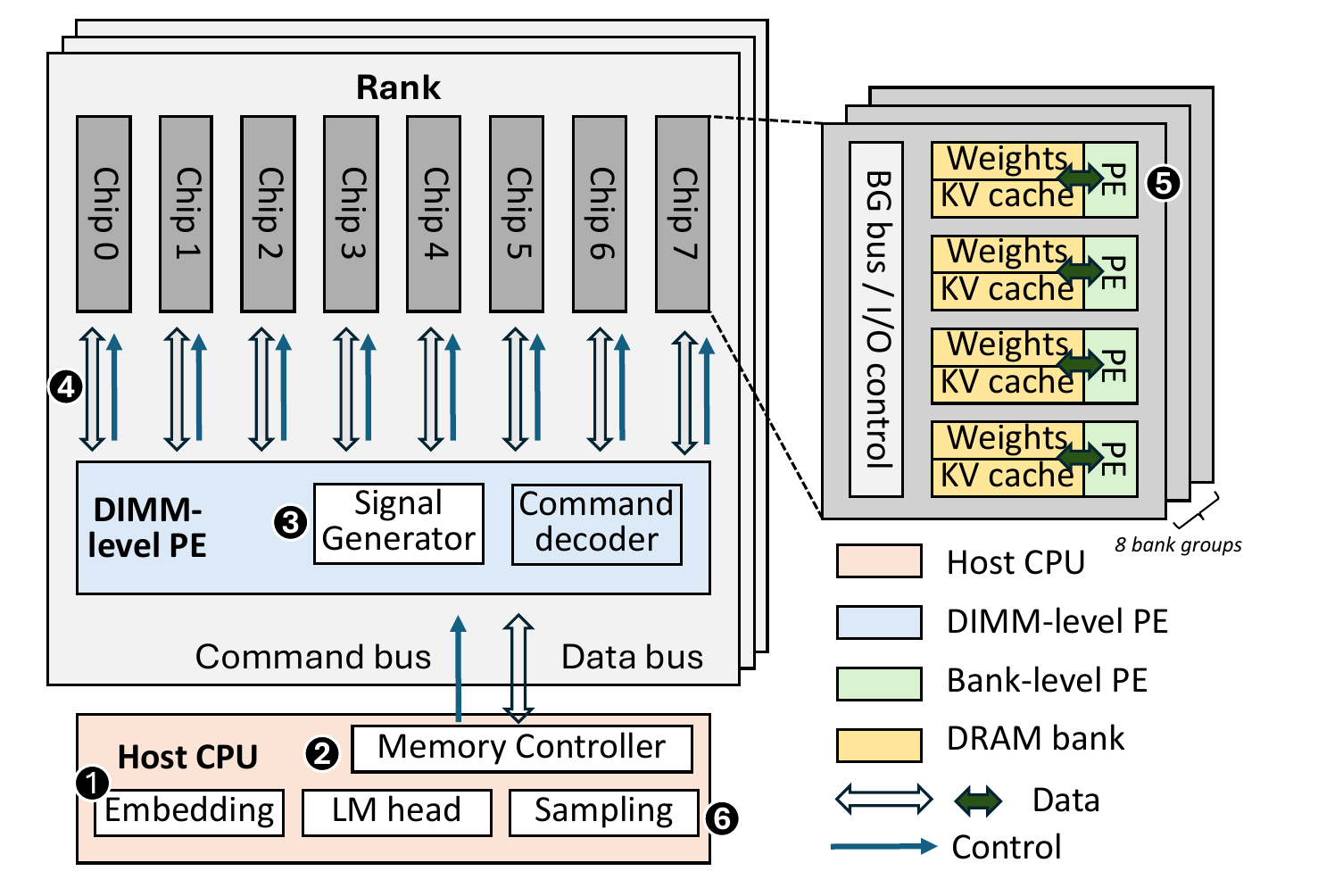}
    \caption{Overview of \sys and the flow of one decoding iteration.}
    \label{fig:bitacc_architecture}
\end{figure}%

\figref{fig:bitacc_architecture} shows \sys and the flow of one decoding iteration. The host CPU performs embedding lookup for the current token~\stepnum{1} and sends the resulting activation vector, together with a launch command, to the DIMM through the memory controller~\stepnum{2}. The DIMM-level PE decodes the command and sequences all decoder blocks~\stepnum{3}. For each projection, it prepares the activations and broadcasts table tiles and control signals to the DRAM chips over the rank's data bus~\stepnum{4}. Each bank has one bank-level PE (256 in the default configuration) that executes the weight-dependent part of the projection and the MAC operations of attention on the weights and the KV cache stored in its bank~\stepnum{5}, and returns partial results, scores, and context fragments over the same bus~\stepnum{4}. Steps \stepnum{3}--\stepnum{5} repeat for every projection of every decoder block. Finally, the host receives the final hidden vector, executes the LM head, and samples the next token~\stepnum{6}.

Embedding lookup and sampling are irregular, and the LM head is a single high-precision projection per token; keeping them on the host limits host--DIMM traffic to one activation vector in each direction per token. Because the weights are stored in ordinary DRAM cells, loading a different model only requires writing them.
\section{\sys: Implementation}
\label{sec:implementation}

\subsection{Bank-Level PE}
\label{sec:impl_bank}

\begin{figure}[t]
    \centering
    \includegraphics[width=\bankpewidth]{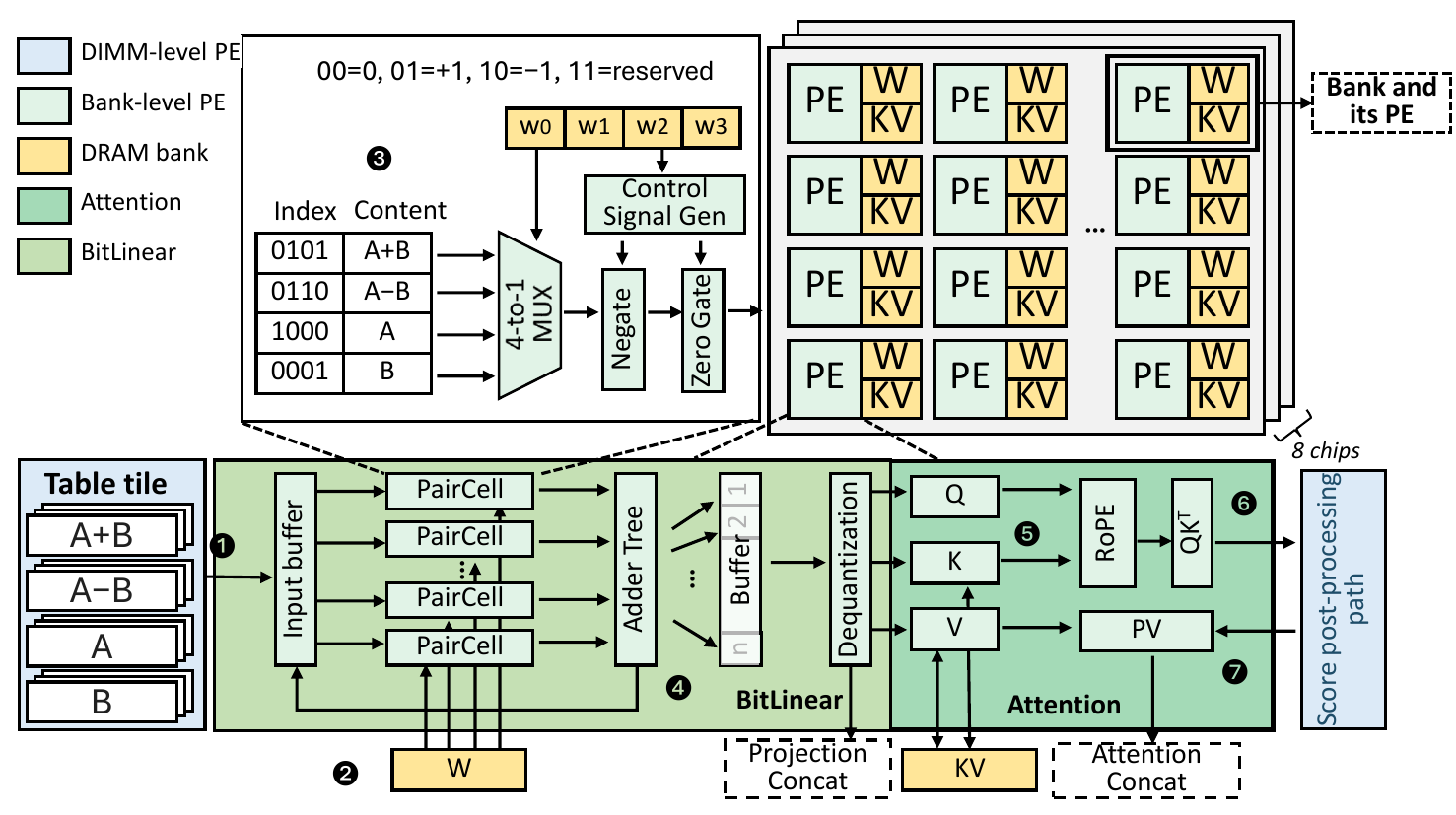}
    \caption{Bank-level PE: ternary datapath (left), PairCell (top), and attention datapath (right).}
    \label{fig:bank_pe}
\end{figure}%

\figref{fig:bank_pe} shows the bank-level PE, which sits at the bank's 128-bit I/O path (\secref{sec:background_dram}).

\head{Ternary datapath.} Before a projection, the PE receives a table tile from the DIMM-level PE into its input buffer~\stepnum{1}. A table tile holds four 16-bit values for each of 32 activation pairs, \ie it covers 64 input activations. In each cycle, the PE fetches 128 bits of weights from its bank~\stepnum{2}, \ie 32 groups of two 2-bit ternary weights. For each group, a \emph{PairCell}~\stepnum{3} selects one of the pair's four values with a 4-to-1 multiplexer and negates it or forces it to zero. An adder tree sums the 32 PairCell outputs, an accumulator adds the sum to the current output element, and, after the last tile, the PE dequantizes the result to BF16~\stepnum{4}. The PairCell uses the pair-selection arithmetic of prior ternary designs~\cite{wang2025bitnetcpp,huang2025tenet}; in \sys, its weights~\stepnum{2} come directly from the bank and its table tile~\stepnum{1} is generated once outside the DRAM chip.

\head{Attention datapath.} For the query, key, and value projections, the dequantized outputs stay in the PE. The PE applies RoPE~\cite{su2024roformer} to the query and the key and appends the new key and value to the bank-resident KV cache~\stepnum{5}. It then reads the cached keys, computes their dot products with the query, and sends the partial scores to the DIMM-level PE~\stepnum{6}. After the DIMM-level PE returns the attention probabilities, the PE reads the cached values and accumulates the probability-weighted sum, \ie the context~\stepnum{7}.

\head{Clocking.} The bank-level PEs operate at 200~MHz, the rate at which a DDR5-3200 chip's 16$n$-prefetch path moves 128-bit words ($3200~\mathrm{MT/s}/16$)~\cite{micron2019ddr5}. One PE thus consumes weights at 3.2~GB/s, and the 256 PEs of the default configuration at up to 819~GB/s.

\subsection{DIMM-Level PE}
\label{sec:impl_dimm}

\begin{figure}[t]
    \centering
    \includegraphics[width=\colfigwidth]{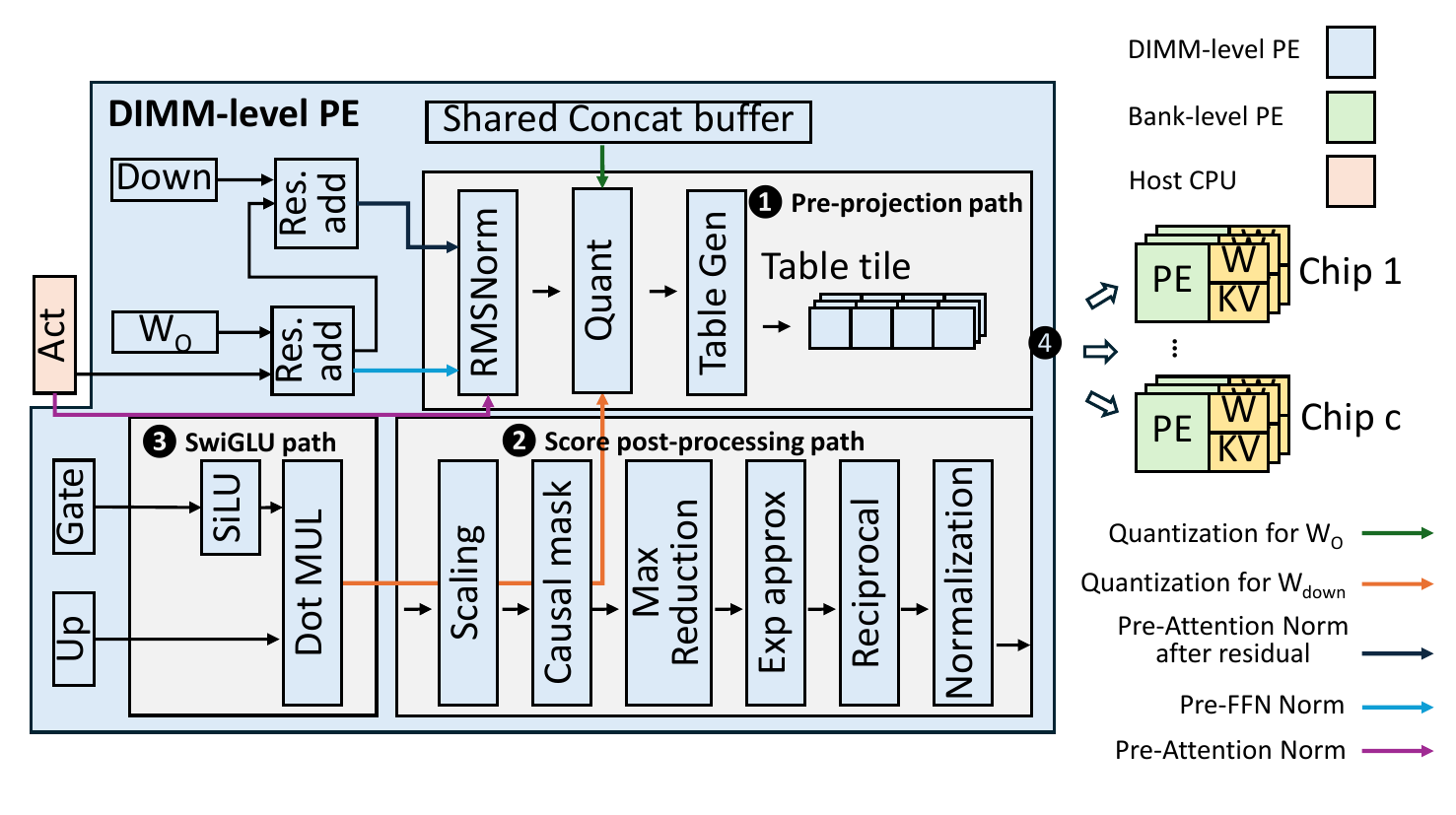}
    \caption{DIMM-level PE.}
    \label{fig:dimm_pe}
\end{figure}%

\figref{fig:dimm_pe} shows the DIMM-level PE, which consists of three processing paths and the datapath to the DRAM chips.

\head{\stepnum{1}\,Pre-projection path.} \sys groups the seven projections of a decoder block into four stages that share one set of table tiles each: (i)~$W_Q$, $W_K$, $W_V$, (ii)~$W_O$, (iii)~$W_{\mathrm{gate}}$, $W_{\mathrm{up}}$, and (iv)~$W_{\mathrm{down}}$. For each stage, the path applies RMSNorm, quantizes the result to 8-bit integers, generates the table tiles (one activation pair per cycle), and broadcasts each tile to all bank-level PEs. The two residual additions of the block are performed at the input of this path.

\head{\stepnum{2}\,Score post-processing path.} This path reduces the partial scores from the chips of the rank, applies scaling and causal masking, and computes softmax (max reduction, exponential approximation, sum reduction, reciprocal, normalization). The probabilities return to the banks that hold the corresponding values.

\head{\stepnum{3}\,SwiGLU path.} This path applies SiLU to the gate vector and multiplies it element-wise with the up vector~\cite{shazeer2020glu}.

\head{\stepnum{4}\,DIMM--bank datapath.} The DIMM-level PE communicates with the DRAM chips over the DIMM's 64-bit data bus, \ie both 32-bit subchannels operated in lockstep (eight x8 chips at DDR5-3200, 25.6~GB/s). This bus is the only path between the two PE levels and carries one transfer at a time. A broadcast sends the same table tile to every chip over that chip's eight data pins.

\head{Buffers and clocking.} One 6-KiB buffer concatenates projection results. The score post-processing path has one softmax unit per bank position and post-processes the heads of a wave in parallel; two buffers hold their scores and exponentials for up to 2{,}049 tokens (32 heads $\times$ 2{,}049 BF16 values, 128~KiB each). Because the DIMM-level PE is built in a logic process, it operates at 666~MHz (our synthesis meets a 1.5-ns clock period).

\subsection{Executing a Decoding Iteration}
\label{sec:impl_dataflow}

\begin{figure}[t]
    \centering
    \includegraphics[width=\colfigwidth]{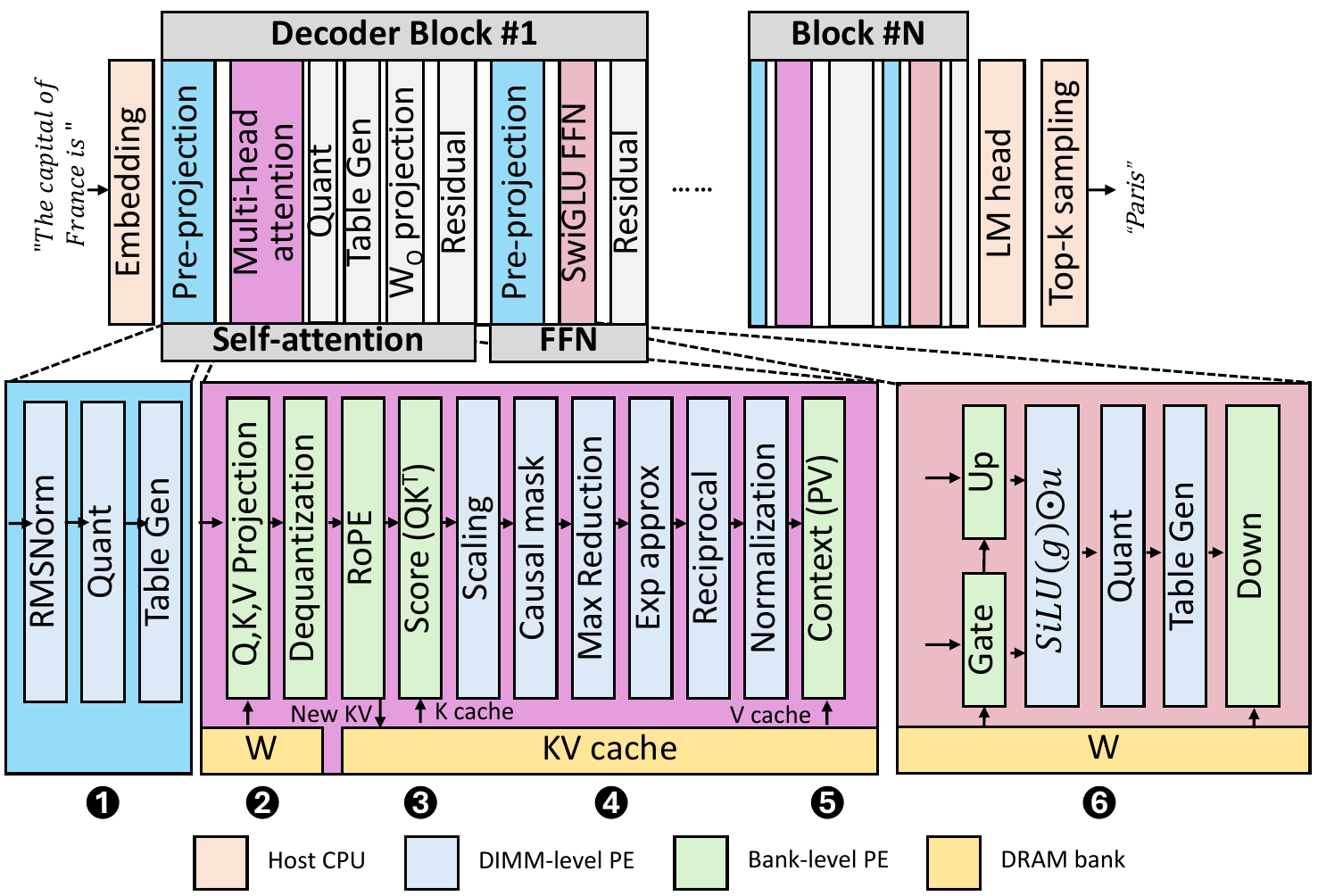}
    \caption{Execution of one decoding iteration in \sys.}
    \label{fig:data_flow}
\end{figure}%

\figref{fig:data_flow} shows how \sys executes a decoder block. The DIMM-level PE's pre-projection path normalizes and quantizes the block input and broadcasts the table tiles~\stepnum{1}. The bank-level PEs compute and dequantize the query, key, and value fragments~\stepnum{2}, apply RoPE, append the new key and value to the KV cache, and compute partial scores~\stepnum{3}. The DIMM-level PE reduces the scores, computes softmax, and returns the probabilities~\stepnum{4}. The bank-level PEs compute the context fragments~\stepnum{5}, which the DIMM-level PE concatenates and feeds to $W_O$, followed by the residual addition. The FFN sublayer~\stepnum{6} repeats this pattern: $W_{\mathrm{gate}}$ and $W_{\mathrm{up}}$ execute in the banks, SwiGLU in the DIMM-level PE, and $W_{\mathrm{down}}$ in the banks, followed by the second residual addition. After the last block, the hidden vector returns to the host.

\subsection{Mapping Weights and the KV Cache to Banks}
\label{sec:impl_mapping}

\begin{figure*}[t]
    \centering
    \includegraphics[width=\textwidth]{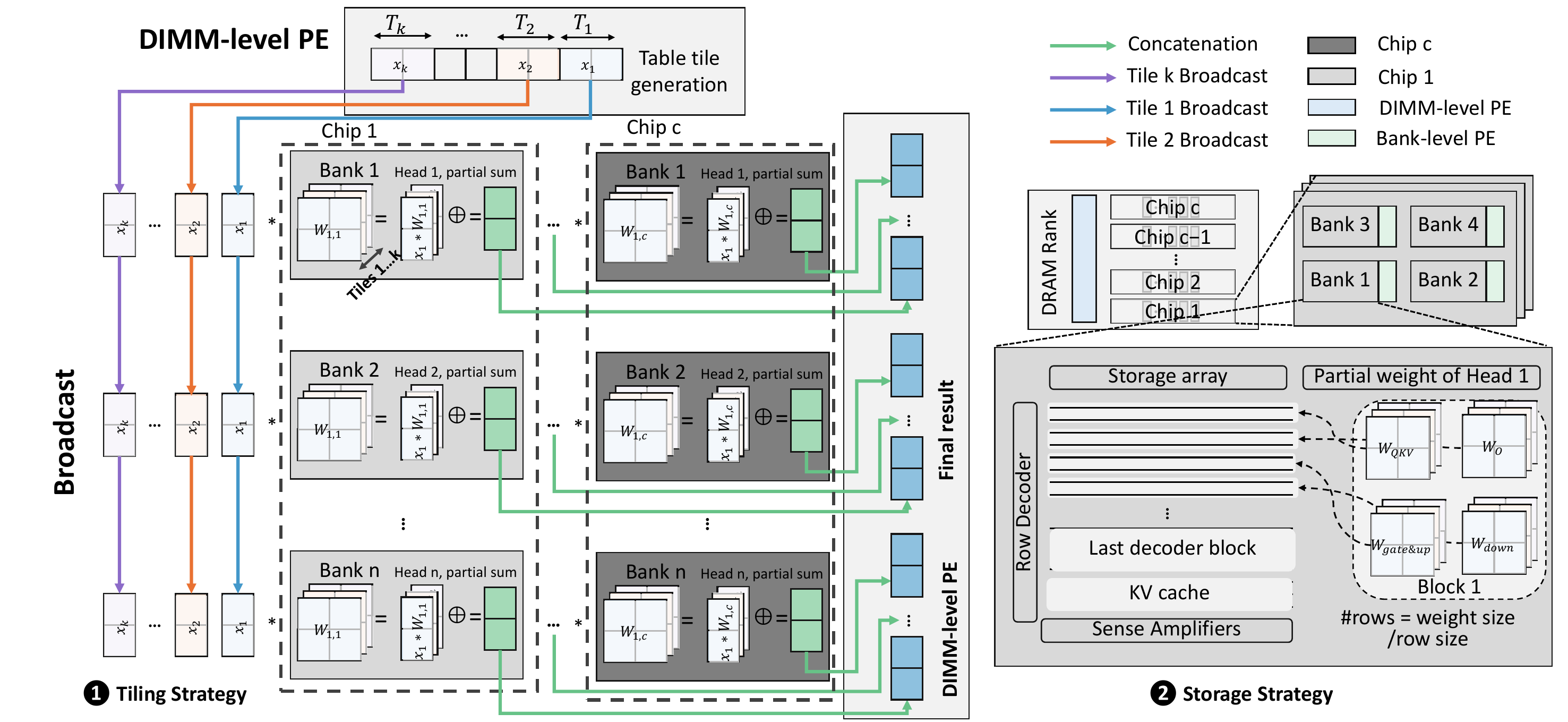}
    \caption{Tiling of projections across banks and chips, and placement of weights and the KV cache within a bank.}
    \label{fig:tiling_storage}
\end{figure*}

\figref{fig:tiling_storage} shows \sys's data mapping.

\head{Head-to-bank mapping.} For $W_Q$, $W_K$, and $W_V$, \sys maps each attention head to one bank position and stripes the head's dimensions across the $C$ chips of the rank: bank $b$ of every chip computes and stores $1/C$ of head $b$. All chips thus hold the same amount of work, and the query, key, and value of a head are produced in the banks that store the head's KV cache. A model with more heads than banks per chip is processed in multiple \emph{waves} (two for the configurations with 40--64 heads). For $W_O$, $W_{\mathrm{gate}}$, $W_{\mathrm{up}}$, and $W_{\mathrm{down}}$, \sys partitions the output elements evenly across all banks.

\head{Tiling.} A projection is processed in tiles of 64 input activations, the amount that one 128-bit weight access covers. Projections with the same input share their table tiles, which reduces the number of tiles that the DIMM-level PE generates and broadcasts per token by 25.0--43.6\% across the evaluated configurations (\eg from 18{,}304 to 12{,}160 for 7B).

\head{Placement.} Within each bank, \sys stores the weights of each layer contiguously in the order in which they are consumed, followed by the KV cache. One row activation therefore serves 21.8--53.7 bank accesses on average, out of at most 64 per row.

\subsection{Scheduling}
\label{sec:impl_pipeline}

\begin{figure}[t]
    \centering
    \includegraphics[width=\colfigwidth]{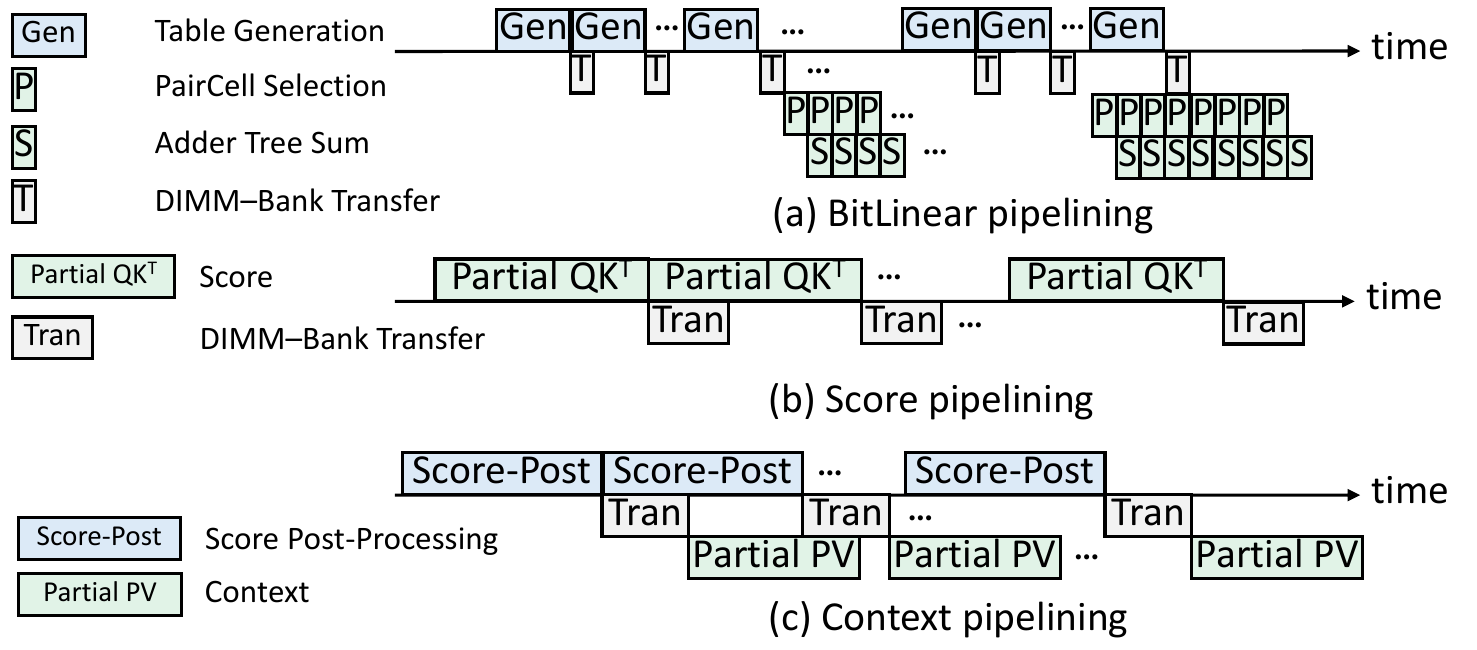}
    \caption{Schedule across the DIMM-level PE and the bank-level PEs for (a)~projections, (b)~score computation, and (c)~context computation.}
    \label{fig:pipeline}
\end{figure}

Because the DIMM-level PE is shared by all banks, \sys's schedule overlaps its work with bank-level computation (\figref{fig:pipeline}). (a)~The DIMM-level PE generates and broadcasts the next table tile while the banks process the current one; each bank-level PE holds two table tiles (2{,}048 bits each), and a tile is overwritten only after the banks have used it. (b)~The banks compute the partial scores of the KV history in chunks of 32 tokens, and the DIMM-level PE receives and reduces the scores of one chunk while the banks compute the next. (c)~Once the DIMM-level PE has executed the passes of softmax that need all scores (maximum and sum), it computes and broadcasts the probabilities of one chunk while the banks accumulate the context of the previous chunk. A chunk of the 32 heads of a wave is 2~KiB of BF16 values. The DIMM--bank bus still carries one transfer at a time, and the DIMM-level PE executes one activity at a time. Our simulator executes this schedule (\secref{sec:methodology}), and \secref{sec:eval_breakdown} quantifies its benefit.

\subsection{Memory Capacity}
\label{sec:impl_capacity}

\begin{table}[t]
\centering
\caption{Model configurations and their memory footprint in \sys at a 2048-token KV history. $H$: hidden dimension. $L$: number of layers.}
\label{tab:capacity}
\tabfont
\setlength{\tabcolsep}{2.6pt}
\renewcommand{\arraystretch}{1.05}
\begin{tabular}{@{}lrrrrrrrr@{}}
\toprule
 & & & & & \multicolumn{3}{c}{\textbf{Memory (GiB)}} & \textbf{Rank} \\
\cmidrule(lr){6-8}
\textbf{Model} & $H$ & FFN & $L$ & Heads & W & KV & Total & \textbf{(GiB)} \\
\midrule
125M & 768  & 3072  & 11 & 12 & 0.02  & 0.06 & 0.22  & 8  \\
350M & 1024 & 3072  & 24 & 16 & 0.08  & 0.19 & 0.48  & 8  \\
700M & 1536 & 4096  & 24 & 16 & 0.16  & 0.38 & 0.96  & 8  \\
1B   & 2048 & 3584  & 24 & 32 & 0.22  & 0.38 & 0.60  & 8  \\
1.5B & 1536 & 9216  & 28 & 32 & 0.34  & 0.44 & 0.80  & 8  \\
2.5B & 2560 & 6912  & 30 & 20 & 0.55  & 0.59 & 1.59  & 8  \\
3.8B & 3840 & 8192  & 24 & 32 & 0.86  & 0.75 & 1.62  & 8  \\
7B   & 4096 & 12032 & 32 & 32 & 1.60  & 1.00 & 2.61  & 8  \\
13B  & 5120 & 13824 & 40 & 40 & 2.95  & 1.56 & 5.93  & 8  \\
30B  & 6656 & 16384 & 60 & 52 & 7.05  & 3.05 & 11.27 & 16 \\
70B  & 8192 & 24576 & 80 & 64 & 16.25 & 5.00 & 21.29 & 32 \\
100B & 8192 & 45568 & 72 & 64 & 23.27 & 4.50 & 27.81 & 32 \\
\bottomrule
\end{tabular}
\end{table}%

\tabref{tab:capacity} lists the projection weights (2 bits per weight), the KV cache (BF16, with each head's per-chip slice padded to the 128-bit access width), and the total memory that \sys's row-aligned placement occupies for each model configuration, and the smallest rank that holds it. The total exceeds the sum of the weights and the KV cache mainly when the number of attention heads is not a multiple of the 32 banks of a chip, because \sys allocates the same rows in every bank (\secref{sec:impl_mapping}). Configurations up to 13B fit in a rank of eight 8-Gb chips, 30B in eight 16-Gb chips, and 70B and 100B in eight 32-Gb chips. We model all chips with 32 banks, the organization of 16-Gb and 32-Gb DDR5 x8 chips; for the 8-Gb chips, which have 16 banks in DDR5~\cite{jedec2020ddr5}, we keep the capacity and halve the rows per bank. Embedding and LM-head weights reside in host memory.
\section{Evaluation Methodology}
\label{sec:methodology}

\head{Simulator.} We extend Ramulator~2.0~\cite{luo2023ramulator2,ramulator2github,bostanci2026cleaning,kim2016ramulator} with the \sys commands and a model of the DIMM-level PE. For each model configuration and KV history, we generate the command trace of one complete decoding iteration (all decoder blocks and the host operations) and replay it under DDR5-3200 timing constraints, including row activation, precharge, and refresh. Durations of PE activities are derived from our RTL. Host operations are modeled analytically, from their operation counts (\eg $2VH$ for an LM head with vocabulary size $V$) and a host arithmetic throughput of $10^{12}$ operations per second. Our model has two execution resources: the bank-level PEs, and the DIMM-level PE together with the rank's data bus. Every activity occupies the resources that it uses for its duration, and it starts only when these resources are free and its operands are complete; the simulator thereby executes the schedule of \secref{sec:impl_pipeline}, and every transfer between the two PE levels occupies the data bus exclusively. For four configurations (125M and 1B at KV histories of 128 and 1024 tokens), we check every issued command against these rules. \tabref{tab:config} lists the evaluated configuration.

\begin{table}[t]
\centering
\caption{Evaluated \sys configuration.}
\label{tab:config}
\tabfont
\setlength{\tabcolsep}{3pt}
\renewcommand{\arraystretch}{1.08}
\begin{tabular}{@{}p{0.24\coltabwidth}p{0.72\coltabwidth}@{}}
\toprule
\textbf{DRAM} & DDR5-3200, 1 DIMM (two 32-bit subchannels in lockstep), 1 rank, 8 x8 chips, 32 banks per chip, 16$n$ prefetch; 8-, 16-, or 32-Gb chips (\tabref{tab:capacity}) \\
\textbf{Bank-level PEs} & 256 (one per bank), 200~MHz; 32 PairCells; BF16 attention datapath \\
\textbf{DIMM-level PE} & 1, 666~MHz; one activation pair per cycle; 32 softmax units; 6-KiB and two 128-KiB buffers \\
\textbf{DIMM--bank bus} & 64 bits, 25.6~GB/s \\
\textbf{Host} & Embedding lookup, LM head, sampling \\
\textbf{Workload} & Batch size 1, one decoding iteration, KV history of 32--2048 tokens \\
\bottomrule
\end{tabular}
\end{table}

\head{Model configurations.} We evaluate the twelve BitNet model configurations (125M to 100B parameters, \tabref{tab:capacity}) for which BitNet.cpp reports throughput~\cite{wang2025bitnetcpp,wang2024bitnetinfra}. All use 2-bit ternary weights, 8-bit BitLinear inputs, and BF16 for all other tensors.

\head{Baselines.} \sys is a PnM mechanism for the main memory of a host. We therefore choose two kinds of baselines. First, as the end-to-end baseline, we use the system that \sys extends: a host that keeps the weights and the KV cache in main memory and runs a state-of-the-art inference engine. We compare \sys against the published decoding throughput of three inference engines on an Apple M2 Ultra, a high-end client system with 800~GB/s of memory bandwidth: BitNet.cpp~\cite{wang2025bitnetcpp,wang2024bitnetinfra}, T-MAC~\cite{wei2025tmac}, and llama.cpp with FP16 weights~\cite{gerganov2023llamacpp}, all as reported by the BitNet.cpp authors~\cite{wang2025bitnetcpp,wang2024bitnetinfra}. The M2 Ultra represents the conventional way to accelerate decoding: it provides GPU-class memory bandwidth to a 24-core CPU, as a discrete GPU does with a separate memory. This comparison favors the baselines: \sys computes in the host's main memory with a single DDR5 DIMM, whose channel provides 25.6~GB/s and whose 256 bank-level PEs read 819~GB/s internally (\secref{sec:impl_bank}). To compare on the same hardware, we also compare \sys against the theoretical upper bound of its own rank: any processor, CPU or GPU, that reads the weights from the rank cannot generate more tokens per second than the channel's 25.6~GB/s divided by the bytes of projection weights per token, unless the weights fit in its caches. BitNet.cpp is the official inference framework of BitNet b1.58 and has the most complete published results (all twelve model configurations, and energy), so we use it as the reference for the context-length and energy results. The published throughput is that of a 128-token generation benchmark that starts from an empty KV cache; comparing it with \sys at a fixed 128-token KV history is thus conservative, and more so at longer histories. Second, prior ternary kernels and accelerators are complementary to \sys, not alternatives to it: \sys's bank-level PE adopts their arithmetic (\secref{sec:impl_bank}). To isolate the benefit of the PnM mechanism from that of the ternary arithmetic, we therefore keep the arithmetic fixed and evaluate three design points that use the same compute units as \sys and differ only in which operands cross the off-chip channel (\secref{sec:eval_locality}). We derive them from \sys's simulated trace: an operand that is not next to the compute units is streamed over the off-chip channel at the channel's bandwidth. Two of these design points correspond to the two approaches of prior PIM designs for LLMs, PIM for projections and PIM for attention (\tabref{tab:pim_compare}), with \sys's arithmetic. We use these design points instead of published results because no prior design executes ternary LLM decoding in DRAM: the designs for ternary weights compute in analog crossbars, ROM, or dedicated compute-in-memory arrays~\cite{malekar2025pimllm,zhang2026bitrom,guan2026tom,jain2020timdnn,zhu2022fat,malhotra2025retern}, whose density, capacity, and cost differ from those of a DDR5 DIMM, and the designs for DRAM, including MVDRAM~\cite{kubo2025mvdram}, use multi-bit or floating-point weights. \sys's results include the time of the host operations.

\head{Area and power.} We synthesize both PEs with Synopsys Design Compiler and the ASAP7 7-nm RVT-TT library~\cite{clark2016asap7}; both meet their clock targets, and we report Design Compiler's vectorless power estimates without scaling them to a DRAM process. Following AttAcc~\cite{park2024attacc}, we scale the bank-level PE's area to a 1z-nm DRAM process as $A_{\mathrm{1z}} = 10\times(15/7)^2\times A_{\mathrm{ASAP7}}$, where the factor of 10 accounts for the lower logic density of a DRAM process. For the DIMM-level PE, we use the synthesized logic area for each head of a wave and estimate its buffers with CACTI~\cite{balasubramonian2017cacti,muralimanohar2007cacti} scaled to 7~nm with FinCACTI~\cite{shafaei2014fincacti}.

\head{Energy.} Following AttAcc~\cite{park2024attacc}, we compute energy per token from the command, byte, and operation counts of the same trace. We derive all DRAM energies from the maximum supply currents of a 16-Gb DDR5-5600 x8 device~\cite{micron2024ddr5revd}. Activating and precharging a 1-KB row costs the activate-precharge current (IDD0, IPP0) above precharge standby for tRC (0.38~nJ). Reading or writing a bit of the array costs the burst read or write current (IDD4R, IPP4R or IDD4W, IPP4W) above active standby for one bit time of the device's data pins (3.20 or 4.29~pJ/bit), and a bit that crosses the data pins additionally costs the I/O current (IDDQ4R or IDDQ4W) above active standby (3.63 or 4.94~pJ/bit). These burst currents include the chip's global datapath, so they overestimate the energy of a bank-level PE's access to its own bank. Refresh and background energy also follow from the device's currents (1.17~W of background power for eight chips). We use AttAcc's per-operation energy for the PE logic and CACTI for the buffers, and static energy also includes the leakage of the PEs and the buffers. We assume that the host consumes 65~W while it executes its operations and 10~W while it waits for the DIMM, and we evaluate the sensitivity to this assumption (\secref{sec:eval_energy}).

\head{Functional verification.} We run three released BitNet b1.58 checkpoints~\cite{onebitllm2024checkpoints} through the complete layer stack of our RTL for one decoding step on multiple prompts per checkpoint, a fixed prompt and passages evenly spaced over the WikiText-2 test set~\cite{merity2017pointer}, and compare the final hidden state and the LM-head logits with the PyTorch reference of each checkpoint (\secref{sec:eval_functional}).
\section{Evaluation}
\label{sec:evaluation}

\subsection{Functional Verification}
\label{sec:eval_functional}

\begin{table}[t]
\centering
\caption{Agreement between our RTL and the PyTorch reference after the complete layer stack, averaged over the evaluated prompts. Cos.: cosine similarity of the final hidden state. Top-1: prompts whose most likely token matches. Top-5: overlap of the five most likely tokens. Top-5000: share of the reference's 5000 most likely tokens that the RTL preserves. PPL ratio: RTL over reference.}
\label{tab:checkpoint-replay}
\tabfont
\setlength{\tabcolsep}{3.2pt}
\renewcommand{\arraystretch}{1.08}
\begin{tabular}{@{}lrrrrrr@{}}
\toprule
\textbf{Checkpoint} & \textbf{Layers} & \textbf{Cos.} & \textbf{Top-1} & \textbf{Top-5} & \textbf{Top-5000} & \makecell[r]{\textbf{PPL}\\\textbf{ratio}} \\
\midrule
\texttt{large} & 24 & 0.9939 & 100.0\% & 88.8\% & 95.6\% & 1.015 \\
\texttt{xl}    & 24 & 0.9946 & 81.3\% & 91.3\% & 95.9\% & 1.061 \\
\texttt{3B}    & 26 & 0.9961 & 93.8\% & 92.5\% & 96.9\% & 0.973 \\
\bottomrule
\end{tabular}
\end{table}

\tabref{tab:checkpoint-replay} compares our RTL with the PyTorch reference of three released checkpoints for one decoding step. For each checkpoint, we evaluate a fixed prompt and passages evenly spaced over the WikiText-2 test set~\cite{merity2017pointer}; each prompt provides a multi-token KV history, the decoded token, and the prediction target, and runs through the complete layer stack of our RTL. We make two observations. First, the RTL completes all layers of all checkpoints, and its final hidden state is close to the reference (cosine similarity of at least 0.9886 for every prompt). \sys is not bit-identical to the reference because the DIMM-level PE approximates the exponential and the reciprocal of softmax and intermediate results are rounded to BF16. Second, these differences rarely change the prediction: across the three checkpoints, the most likely token matches the reference for 91.7\% of the prompts, the five most likely tokens agree by 90.8\% on average, and 96.1\% of the reference's 5000 most likely tokens are preserved. Every mismatch of the most likely token occurs where the reference itself is nearly undecided: its most likely token has a probability of at most 12.6\% and leads the next one by at most 3.4 percentage points.

\subsection{Decoding Throughput}
\label{sec:eval_e2e}

\begin{figure*}[t]
    \centering
    \includegraphics[width=\textwidth]{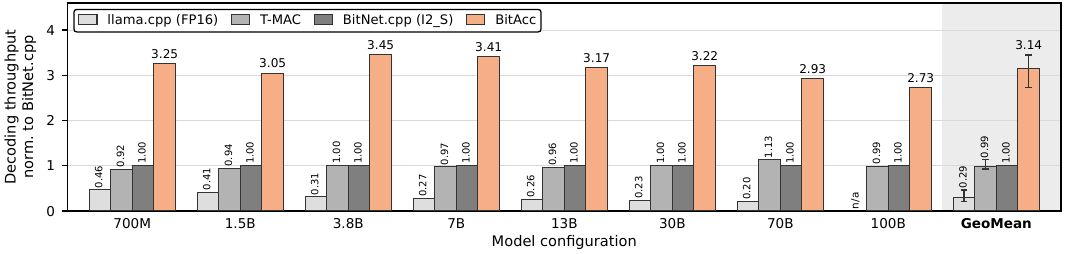}
    \caption{Decoding throughput at a 128-token KV history, normalized to BitNet.cpp (I2\_S) on an Apple M2 Ultra. Whiskers: minimum and maximum across model configurations.}
    \label{fig:end-to-end-throughput}
\end{figure*}

\figref{fig:end-to-end-throughput} shows the decoding throughput of \sys at a 128-token KV history and of llama.cpp (FP16), T-MAC, and BitNet.cpp on an Apple M2 Ultra, normalized to BitNet.cpp's I2\_S kernel, which, like \sys, stores each ternary weight in 2 bits, for the eight model configurations (700M to 100B) with published per-kernel throughput~\cite{wang2025bitnetcpp}. We make four observations. First, \sys improves throughput by 3.14\x on geometric mean over BitNet.cpp (2.73--3.45\x), by 3.18\x over T-MAC (2.59--3.52\x), and by 10.87\x over llama.cpp (7.00--14.38\x; llama.cpp reports no result for 100B). Second, the improvement is consistent across model sizes: from the smallest (700M) to the largest (100B) configuration, \sys's throughput decreases from 775 to 17.7 tokens/s and BitNet.cpp's from 238 to 6.5 tokens/s, \ie the speedup changes only from 3.25\x to 2.73\x. Third, the improvement does not depend on the choice of BitNet.cpp kernel: over the fastest BitNet.cpp kernel of each configuration (I2\_S, TL1, or TL2), \sys improves throughput by 2.93\x on geometric mean (2.37--3.43\x). Fourth, \sys exceeds the theoretical upper bound of its own rank (\secref{sec:methodology}) by 5.1--17.3\x, because its bank-level PEs read the weights at 132--443~GB/s. The weights of these configurations (0.17--25.0~GB) exceed the caches of a client processor.

\subsection{Sensitivity to Context Length}
\label{sec:eval_context}

\begin{figure*}[t]
    \centering
    \includegraphics[width=\textwidth]{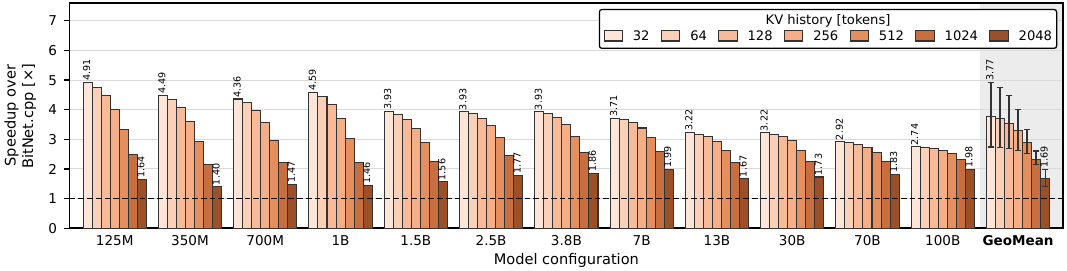}
    \caption{Decoding speedup of \sys over BitNet.cpp for KV histories of 32--2048 tokens. Whiskers: minimum and maximum across model configurations.}
    \label{fig:context-history-speedup}
\end{figure*}

\figref{fig:context-history-speedup} shows \sys's speedup over BitNet.cpp as the KV history grows from 32 to 2048 tokens; BitNet.cpp's throughput is that of its 128-token benchmark for every history (\secref{sec:methodology}).\footnote{\figref{fig:context-history-speedup} uses the BitNet.cpp throughput reported for all twelve configurations~\cite{wang2024bitnetinfra}; \figref{fig:end-to-end-throughput} uses the per-kernel throughput reported for eight configurations~\cite{wang2025bitnetcpp} and normalizes to the I2\_S kernel. At a 128-token history, the speedup is 3.55\x across the twelve configurations of \figref{fig:context-history-speedup}; the four smallest configurations, which only the former source reports, have the largest speedups.} We make three observations. First, across all 84 combinations of model configuration and history, \sys's geometric-mean speedup is 2.93\x. Second, the speedup decreases with the history, from 3.77\x at 32 tokens to 1.69\x at 2048 tokens, because each cached token adds, per head and per layer, a key and a value that the banks read, a score that crosses the bus to the DIMM-level PE, and a probability that crosses it back. Third, \sys is faster than BitNet.cpp in every configuration (at least 1.40\x at 2048 tokens).

\subsection{Contribution of Operand Locality}
\label{sec:eval_locality}

\begin{figure*}[t]
    \centering
    \includegraphics[width=\textwidth]{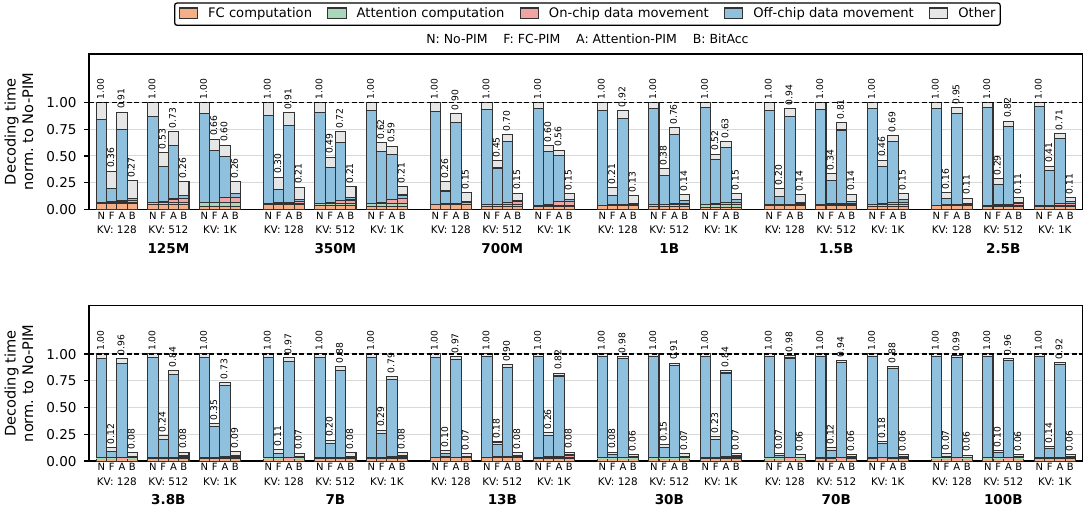}
    \caption{Decoding time of four design points that differ only in operand locality, normalized to No-PIM.}
    \label{fig:memory-time-breakdown}
\end{figure*}

\begin{figure}[t]
    \centering
    \includegraphics[width=\widecolfig]{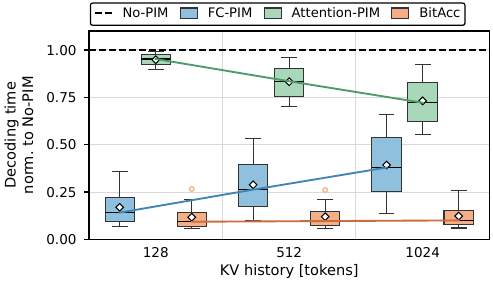}
    \caption{Distribution of the normalized decoding time across the twelve model configurations. Lines: medians. Diamonds: means.}
    \label{fig:locality-distribution}
\end{figure}%

To quantify how much each form of operand locality contributes, we evaluate four design points for ternary LLM decoding that use \sys's compute units and differ only in which operands cross the off-chip channel (25.6~GB/s): \emph{No-PIM} (weights and KV cache), \emph{FC-PIM} (KV cache only), \emph{Attention-PIM} (weights only), and \emph{\sys} (neither). We simulate \sys and derive the other three design points from its trace (\secref{sec:methodology}). Off-chip data movement is the time during which decoding waits for data to cross the data pins of the DRAM chips; for every design point, a transfer that overlaps computation counts only for the time that it is not hidden. In \sys, off-chip data movement consists of the table-tile broadcasts and the transfers between the two PE levels that the schedule does not hide. \figref{fig:memory-time-breakdown} breaks the decoding time down by component for every model configuration at KV histories of 128, 512, and 1024 tokens. \figref{fig:locality-distribution} summarizes the same data: for each KV history, it shows the distribution of the decoding time across the twelve model configurations, normalized to No-PIM (lower is better).

We make four observations. First, off-chip data movement dominates No-PIM, and its share grows with model size (at a 128-token history, from 77\% for 125M to 95\% for 100B). Second, FC-PIM loses effectiveness as the context grows: its median normalized time rises from 0.14 at 128 tokens to 0.38 at 1024 tokens, because the growing KV cache still crosses the channel. Third, Attention-PIM shows the complementary trend (0.95 to 0.72), because the weights, which dominate at short contexts, still cross the channel. Fourth, \sys is the fastest design point in every configuration (0.06--0.27 of No-PIM's time), and its median barely changes with the context (0.09--0.10). Across the 36 configurations, \sys reduces the time that decoding waits for off-chip data movement by 103\x on geometric mean (22--524\x) over No-PIM, \ie from 91\% to 9\% of the decoding time on average. We conclude that, at batch size one, \emph{both} the weights and the KV cache must be local to the compute units.

\subsection{Decoding-Time Breakdown}
\label{sec:eval_breakdown}

\begin{table}[t]
\centering
\caption{Breakdown of \sys's decoding time (\%). Each interval between two issued commands is charged to the command that starts it, so an activity that overlaps another is charged only for its exposed time. BL: ternary projections. Attn: attention. Tiles: table-tile generation and broadcast. Vec: DIMM-level vector operations. Xfer: transfers between the two levels. DRAM: row activation, precharge, refresh.}
\label{tab:time_breakdown}
\tabfont
\setlength{\tabcolsep}{2.2pt}
\renewcommand{\arraystretch}{1.05}
\begin{tabular}{@{}llrrrrrrr@{}}
\toprule
 & & \multicolumn{2}{c}{\textbf{Bank-level}} & \multicolumn{2}{c}{\textbf{DIMM-level}} & & & \\
\cmidrule(lr){3-4}\cmidrule(lr){5-6}
\textbf{KV} & \textbf{Model} & BL & Attn & Tiles & Vec & Xfer & DRAM & Host \\
\midrule
\multirow{7}{*}{128}
 & 125M & 22.1 & 7.1 & 1.1 & 42.6 & 5.0 & 8.9 & 13.1 \\
 & 700M & 27.9 & 7.7 & 0.8 & 41.7 & 4.5 & 9.8 & 7.6 \\
 & 3.8B & 36.4 & 4.1 & 0.4 & 37.3 & 3.7 & 10.3 & 7.8 \\
 & 7B   & 39.5 & 3.2 & 0.4 & 37.2 & 3.3 & 11.5 & 4.9 \\
 & 30B  & 51.9 & 3.1 & 0.3 & 29.1 & 2.7 & 10.5 & 2.3 \\
 & 100B & 54.2 & 1.4 & 0.2 & 24.3 & 1.9 & 17.2 & 0.9 \\
 & \textbf{Mean (12)} & \textbf{37.0} & \textbf{4.7} & \textbf{0.5} & \textbf{36.6} & \textbf{4.0} & \textbf{11.4} & \textbf{5.7} \\
\midrule
\multirow{7}{*}{1024}
 & 125M & 12.2 & 29.3 & 0.6 & 28.4 & 13.7 & 8.6 & 7.2 \\
 & 700M & 15.6 & 32.1 & 0.4 & 26.3 & 11.8 & 9.6 & 4.2 \\
 & 3.8B & 24.8 & 21.3 & 0.3 & 26.9 & 11.8 & 9.6 & 5.3 \\
 & 7B   & 28.9 & 18.0 & 0.3 & 28.5 & 10.3 & 10.5 & 3.6 \\
 & 30B  & 37.5 & 17.2 & 0.2 & 22.4 & 8.7  & 12.4 & 1.6 \\
 & 100B & 46.5 & 9.0  & 0.1 & 21.5 & 5.5  & 16.6 & 0.8 \\
 & \textbf{Mean (12)} & \textbf{25.6} & \textbf{22.1} & \textbf{0.3} & \textbf{25.9} & \textbf{11.7} & \textbf{10.9} & \textbf{3.5} \\
\bottomrule
\end{tabular}
\end{table}%

\tabref{tab:time_breakdown} breaks \sys's decoding time down by activity. We make three observations. First, once the weights no longer cross the off-chip channel, the activation-dependent work that \sys executes \emph{once} becomes comparable to the weight-dependent work that 256 bank-level PEs execute in parallel: at a 128-token history, the bank-level PEs account for 41.8\% of the decoding time on average and the DIMM-level PE for 37.2\%, almost all of it vector operations. The generation and broadcast of table tiles take only 0.5\%, because the schedule hides them behind the bank-level projections. Second, the bank-level share grows with model size (29.2\% for 125M, 55.6\% for 100B), because the weight-dependent work grows quadratically and the DIMM-level work linearly with the hidden dimension. Third, as the context grows from 128 to 1024 tokens, time shifts to bank-level attention (4.7\% to 22.1\%) and to transfers between the two levels (4.0\% to 11.7\%).

\head{Benefit of the schedule.} To isolate the benefit of the schedule of \secref{sec:impl_pipeline}, we simulate \sys with the two PE levels executing one after another. The schedule improves throughput by 1.16\x on geometric mean (1.09--1.20\x) across the 84 configurations of \secref{sec:eval_context}. Most of the benefit comes from hiding the table tiles, which account for 16.3\% of the decoding time without the schedule at a 128-token history, on average, and for 0.5\% with it.
\subsection{Sensitivity to the DIMM-Level PE}
\label{sec:eval_dimm}

\begin{figure*}[t]
    \centering
    \includegraphics[width=\textwidth]{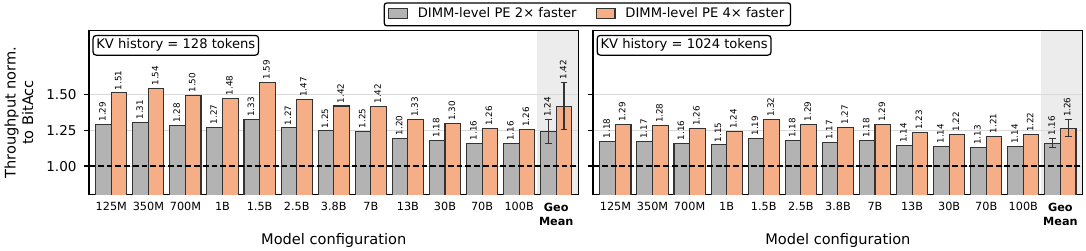}
    \caption{Decoding throughput with a faster DIMM-level PE, normalized to \sys. Whiskers: minimum and maximum across model configurations.}
    \label{fig:dimm-sensitivity}
\end{figure*}

To quantify how the speed of the shared DIMM-level PE affects \sys, we evaluate two variants that change only the speed of its arithmetic: 2\x and 4\x faster (\eg a wider vector datapath). All transfers are unchanged. \figref{fig:dimm-sensitivity} shows the results. We make two observations. First, a 2\x (4\x) faster DIMM-level PE improves throughput by 1.24\x (1.42\x) on geometric mean at a 128-token history, and by 1.16\x (1.26\x) at 1024 tokens, where a larger share of the decoding time is spent on attention and transfers. Second, generating table tiles 8\x faster does \emph{not} change the decoding time of any configuration: a table tile takes 128 controller cycles to broadcast but only 77 to generate, so the bus determines the duration of a table load, and the schedule hides the table load behind the bank-level projections. A DIMM-level PE with negligible arithmetic latency bounds the improvement at 1.65\x (1.38\x at 1024 tokens). We conclude that, once \sys relieves the pressure on the off-chip memory channel (\secref{sec:eval_locality}), the decoding time shifts to the bank-level PEs and to the vector operations of the DIMM-level PE (36.6\% at a 128-token history, \tabref{tab:time_breakdown}), and the DIMM-level PE is straightforward to improve: it exists once, is built in a logic process, and can therefore be scaled independently of the DRAM chips.

\subsection{Scaling with Bank-Level PEs and Chips}
\label{sec:eval_scaling}

\begin{figure*}[t]
    \centering
    \includegraphics[width=\textwidth]{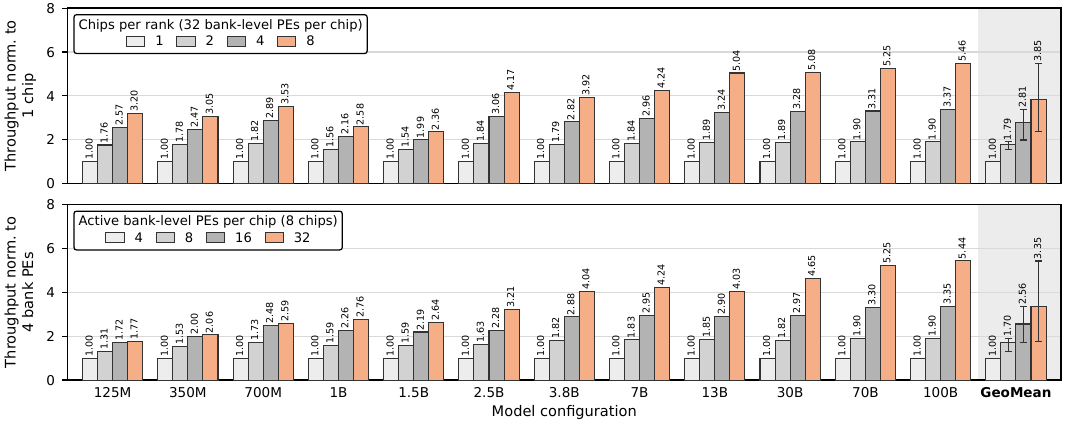}
    \caption{Decoding throughput as the number of chips per rank (top) and of active bank-level PEs per chip (bottom) increases, at a 1024-token KV history.}
    \label{fig:bank-pe-scaling}
\end{figure*}

\figref{fig:bank-pe-scaling} shows \sys's throughput as the number of chips and of active bank-level PEs per chip increases. Because the all-bank commands of our simulator address every bank of every chip, this experiment uses the cycle counts of the command plan from which the trace is generated, issued with the schedule of \secref{sec:impl_pipeline} but without the timing constraints of the DRAM commands that the simulator adds. It varies the number of compute units and keeps the data mapping; it does not limit a configuration to the capacity of a smaller rank. We make two observations. First, scaling from one to eight chips improves throughput by 3.85\x on geometric mean (2.36--5.46\x), and scaling from 4 to 32 bank-level PEs per chip by 3.35\x (1.77--5.44\x). Second, larger configurations scale better: their weight matrices give every bank-level PE enough work, whereas small configurations are dominated by the DIMM-level PE and the transfers (\secref{sec:eval_breakdown}). Unlike adding CPU cores (\secref{sec:motivation_profiling}), adding chips to \sys adds both compute units and the bandwidth that feeds them.

\subsection{Area and Power}
\label{sec:eval_area}

\begin{table}[t]
\centering
\caption{Area and power of \sys's processing engines. Only the area of the bank-level PEs is scaled to the DRAM process; all powers are ASAP7 estimates.}
\label{tab:area_power}
\tabfont
\setlength{\tabcolsep}{2pt}
\renewcommand{\arraystretch}{1.08}
\begin{tabular}{@{}lrrr@{}}
\toprule
\textbf{Component} & \makecell[r]{\textbf{Area}\\\textbf{(mm$^2$)}} & \makecell[r]{\textbf{Relative to}\\\textbf{16-Gb die}} & \makecell[r]{\textbf{Dyn./leak.}\\\textbf{power (mW)}} \\
\midrule
1 bank PE (1z-equiv.) & 0.6822 & 1.03\% & 4.85 / 0.01 \\
256 bank PEs ($8\times32$) & 174.652 & 32.95\% & 1242.78 / 2.90 \\
DIMM PE logic (ASAP7) & 0.1132 & -- & 106.07 / 0.09 \\
DIMM buffers (6+128+128 KiB) & 0.0315 & -- & 26.74 / 7.58 \\
\midrule
\textbf{Total} & \textbf{174.797} & -- & \textbf{1375.59 / 10.57} \\
\bottomrule
\end{tabular}
\end{table}%

\tabref{tab:area_power} reports the area and power of the PEs. One bank-level PE occupies 0.0149~mm$^2$ in ASAP7 and 0.68~mm$^2$ after scaling to a 1z-nm DRAM process. The 32 bank-level PEs of a chip occupy 21.83~mm$^2$, \ie 32.95\% of a 66.26-mm$^2$ 16-Gb DDR5 die~\cite{choe2022ddr5}, the density that we use as the area reference for all configurations. We add this area to the die, so the storage capacity is unchanged. The DIMM-level PE occupies only 0.14~mm$^2$, because it exists once and is built in a logic process. The powers are Design Compiler's vectorless estimates in ASAP7 at 0.7~V, with an input static probability of 0.5 and 0.1 transitions per cycle. We do not scale them to the DRAM process: the $10\times(15/7)^2$ factor applies only to the area.

\subsection{Energy}
\label{sec:eval_energy}

\begin{figure*}[t]
    \centering
    \includegraphics[width=\textwidth]{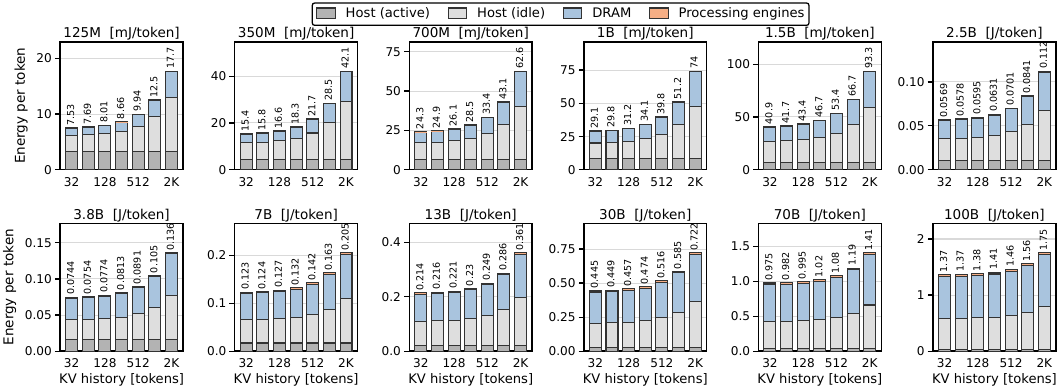}
    \caption{Energy per token of the \sys system for KV histories of 32--2048 tokens.}
    \label{fig:energy_consumption}
\end{figure*}

\begin{table}[t]
\centering
\caption{Energy-per-token reduction of \sys over BitNet.cpp for different host idle powers (geometric mean over KV histories).}
\label{tab:energy_sens}
\tabfont
\setlength{\tabcolsep}{5pt}
\begin{tabular}{@{}lrrrr@{}}
\toprule
\textbf{Host idle power} & \textbf{700M} & \textbf{7B} & \textbf{70B} & \textbf{Geo. mean} \\
\midrule
0~W            & 8.26\x & 12.84\x & 13.27\x & 11.21\x \\
10~W (default) & 4.27\x & 7.48\x  & 7.77\x  & 6.29\x \\
20~W           & 2.89\x & 5.28\x  & 5.50\x  & 4.38\x \\
\bottomrule
\end{tabular}
\end{table}%

\figref{fig:energy_consumption} shows the energy per token of the \sys system. We make three observations. First, the host and the DRAM consume almost all of the energy: for the 700M, 7B, and 70B configurations, the host accounts for 44--71\%, mostly while it waits for the DIMM, DRAM for 28--54\%, and the PEs for at most 2.4\%. Most of the DRAM energy is spent on the array accesses of the bank-level PEs (19--47\% of the total), whose share grows with the number of weights; it is an upper bound, because the burst currents that we charge for these accesses include the chip's global datapath (\secref{sec:methodology}). Second, energy per token grows by 1.95\x on geometric mean from a 32-token to a 2048-token history. Third, for the three configurations with published BitNet.cpp energy (700M, 7B, and 70B: 0.140, 1.068, and 8.42~J per token~\cite{wang2024bitnetinfra}), \sys consumes 0.033, 0.143, and 1.083~J per token on geometric mean, \ie 4.27\x, 7.48\x, and 7.77\x less (15.90\% of BitNet.cpp's energy on geometric mean). \tabref{tab:energy_sens} shows that this reduction is 4.38--11.21\x for host idle powers of 20--0~W, \ie \sys reduces energy per token in all cases, and by more on hosts with lower idle power.
\section{Discussion}
\label{sec:discussion}

\head{Batching and prefill.} With a batch of $B$ requests, or with the tokens of a prompt during prefill, the weights are shared but each request has its own table tiles. A bank-level PE can reuse each fetched weight word for all $B$ requests if it buffers $B$ table tiles, which amortizes the weight fetch at the cost of buffers and selection logic that grow with $B$. In this work, \sys targets batch-size-one decoding; prefill can be executed on the host, which then writes the resulting KV cache to the DIMM.

\head{Longer contexts.} \sys's speedup decreases with the context because scores and probabilities cross the bus once per cached token (\secref{sec:eval_context}). Performing the max and sum reductions of softmax in the bank-level PEs could reduce this traffic to a few values per head.

\head{Low-precision KV cache.} \sys stores the KV cache in BF16, the format of BitNet b1.58's activations. KV-cache quantization~\cite{liu2024kivi,oscar2026kv} is complementary to \sys: it would reduce the KV traffic inside the banks, the memory that the KV cache occupies (\tabref{tab:capacity}), and the width of the attention datapath.

\head{Grouped-query attention.} All evaluated configurations use multi-head attention. Some ternary LLMs, such as BitNet-b1.58-2B-4T (20 query heads and 5 KV heads)~\cite{ma2025bitnet2b4t}, use grouped-query attention (GQA)~\cite{ainslie2023gqa}, in which $g$ query heads share one KV head. \sys can map such a model in two ways. First, it can place each KV head and its $g$ query heads at one bank position: the KV cache is stored once, but each of these banks computes the attention of $g$ query heads, and fewer banks share the attention work. Second, it can replicate each KV head at the bank positions of its $g$ query heads: all banks share the attention work, but the KV cache and its writes grow by $g\times$. Evaluating this trade-off is future work.

\head{Other low-bit formats.} The hierarchical split relies on prepared activations that are small and shared by all banks. For weights with more bits, the prepared activations grow exponentially with the number of weight bits per group~\cite{wei2025tmac,mo2025luttensorcore}, which increases the traffic to the banks and the bank-level buffers.

\head{Adoption and future work.} \sys requires changes to the DRAM chip (the bank-level PEs and their commands) and to the DIMM (the DIMM-level PE), and a model whose weights and KV cache fit in one rank (\secref{sec:impl_capacity}). We evaluate \sys with a cycle-level simulator and pre-layout synthesis in a 7-nm logic process, and we leave a physical design of the bank-level PE in a DRAM process to future work.

\section{Related Work}
\label{sec:related_work}

To our knowledge, \sys is the first processing-near-memory architecture in DRAM that is designed for ternary LLMs, and the first architecture that splits ternary LLM decoding between bank-level processing engines and a shared DIMM-level processing engine that prepares the activations once for all banks. \sys is an end-to-end memory architecture, not a ternary arithmetic kernel. Prior ternary kernels, accelerators, and analog or ROM-based PIM designs define how a ternary projection is computed; \sys defines where the projections and attention of a complete decoding iteration execute and how their operands reach them. \sys is therefore complementary to these works: such a kernel can serve as the projection datapath of \sys's bank-level PE. We compare \sys qualitatively to the most closely related works in \secref{sec:motivation_prior} and discuss related work in more detail in this section.

\head{Ternary and low-bit kernels and accelerators.} BitNet.cpp~\cite{wang2025bitnetcpp}, T-MAC~\cite{wei2025tmac}, and T-SAR~\cite{oh2025tsar} develop ternary and low-bit kernels for CPUs, and T-MAN~\cite{wei2025tman} for NPUs; they use table lookups to avoid weight dequantization or multiplications. LUT Tensor Core~\cite{mo2025luttensorcore} and Platinum~\cite{shan2026platinum} propose specialized LUT datapaths, and Geens et al.~\cite{geens2026ternarylut} formalize the design space of LUT-based accelerators for ternary LLMs with a hardware generator and a cost model. TeLLMe~\cite{qiao2026tellme}, TENET~\cite{huang2025tenet}, TerEffic~\cite{yin2025tereffic}, VitaLLM~\cite{lin2026vitallm}, and PENSA~\cite{kalyanasundaram2026pensa} build FPGA and ASIC accelerators for ternary LLMs. \sys's PairCell adopts the pairwise grouping, sign symmetry, and zero gating of these designs (\secref{sec:background_lut}). In these works, the activation-dependent and the weight-dependent parts of a projection execute in the same compute unit, and the weights and the KV cache are fetched from a separate memory, except in TerEffic's fully on-chip design~\cite{yin2025tereffic}. In contrast, \sys separates table generation from selection, executes selection where the weights are stored, and is thereby limited by DRAM-internal rather than off-chip bandwidth.

\head{PIM for Transformers and LLMs.} PIM reduces data movement by placing computation in or near memory~\cite{mutlu2022primer,Mutlu2019PracticalPIM,mutlu2013memoryscaling,mutlu2014research,boroumand2018google,mutlu2019processing,ghose2019pimworkload,oliveira2021damov,mutlu2021intelligent,mutlu2025memorycentric}. Processing-near-memory designs accelerate a wide range of workloads~\cite{ahn2015tesseract,ahn2015pei,boroumand2018google,boroumand2019conda,boroumand2021googleedge,hsieh2016tom,hsieh2016impica,kim2018grim,singh2020nero,fernandez2020natsa,giannoula2021syncron,giannoula2022sparsep,gomezluna2022prim,gomezluna2023mlpim,oliveira2022nnpim,devaux2019upmem,chen2023simplepim,rhyner2024pimopt,hyun2024pathfinding,gomezluna2021cut,item2023transpimlib,lee2021commercialpim,kwon2021fimdram,kim2022aquabolt,he2020newton,lee2022aim,niu2022hybridbonding,kwon2019tensordimm,ke2022axdimm}, and processing-using-memory designs compute with the memory cells themselves~\cite{seshadri2013rowclone,seshadri2017ambit,hajinazar2021simdram,li2017drisa,deng2018dracc,gao2019computedram,olgun2022pidram,ferreira2022pluto,yuksel2024functionally,yuksel2024simultaneous,oliveira2024mimdram,gao2022fracdram,oliveira2025proteus,mutlu2024pud,wong2026darthpum}. Recent processing-using-DRAM works characterize and improve its reliability~\cite{yuksel2025pudhammer,tokuda2026pudghost,kubo2025pudtune,soleimani2025wisedram,zingraff2026pudim}, analyze its security~\cite{yuksel2026pimsecurity}, revisit its bit-serial data layout~\cite{oliveira2026pipedram,tegge2026broad,tegge2026shifting,zhang2026layouts}, provide compilers and simulators for it~\cite{zheng2026pudding,kusnezoff2026gem5cimd}, and extend it to comparison, random number generation, and device signatures~\cite{tokuda2026clutch,yuksel2025simratrng,baser2026simrapuf}. None of these works targets ternary LLM decoding. DRAM manufacturers have built prototypes that place a processing unit next to each bank or pair of banks: Samsung's HBM-PIM and LPDDR5-PIM~\cite{lee2021commercialpim,kwon2021fimdram,kim2022aquabolt} and SK hynix's AiM~\cite{he2020newton,lee2022aim} with floating-point MAC units, and UPMEM's PIM system~\cite{devaux2019upmem} with a general-purpose core per bank, which prior works characterize~\cite{gomezluna2021cut,gomezluna2022prim,hyun2024pathfinding} and program for a wide range of workloads~\cite{giannoula2022sparsep,gomezluna2023mlpim,chen2023simplepim,item2023transpimlib,rhyner2024pimopt}. Alibaba's process-near-memory engine resides on a logic die that is hybrid-bonded to the DRAM die~\cite{niu2022hybridbonding}, and AXDIMM~\cite{ke2022axdimm,kim2022aquabolt} and TensorDIMM~\cite{kwon2019tensordimm} place an accelerator in the buffer device of a DIMM. Samsung and SK hynix have demonstrated Transformer and LLM inference on their PIM devices~\cite{kim2023samsungpnm,kim2024aimx}. Unlike these DIMM-level accelerators, \sys's DIMM-level PE does not read the weights: it prepares the activations once for all bank-level PEs, which read the weights from their own banks. TransPIM~\cite{zhou2022transpim}, PIM-GPT~\cite{wu2024pimgpt}, SAL-PIM~\cite{han2025salpim}, and PIM-AI~\cite{ortega2024pimai} accelerate Transformer inference with PIM. PIM-GPT and CENT~\cite{gu2025cent} execute both the projections and attention with MAC units next to the banks and execute nonlinear operations in a shared unit outside the banks; in \sys, the shared unit also executes the activation-dependent part of every projection, once for all banks, so that the banks' projection datapath needs no multiplier. AttAcc~\cite{park2024attacc}, NeuPIMs~\cite{heo2024neupims}, and PAPI~\cite{he2025papi} target batched datacenter inference and execute attention in PIM (\secref{sec:motivation_prior}); Duplex~\cite{yun2024duplex} executes decoding attention and lightly loaded experts of mixture-of-experts models in PIM units on the HBM logic die. IANUS~\cite{seo2024ianus}, FACIL~\cite{seo2025facil}, and P$^3$-LLM~\cite{chen2026p3llm} execute the FC layers of decoding in PIM next to an NPU or a system-on-chip, and FACIL and P$^3$-LLM target on-device inference, as do the LPDDR5-based CD-PIM~\cite{lin2026cdpim} and Fold-PIM~\cite{jeun2025foldpim}; LP5X-PIM Sim~\cite{cha2026lp5xpimsim} simulates Samsung's LPDDR5X-PIM. Among these, P$^3$-LLM is the closest to \sys: it executes the matrix--vector multiplications of decoding in PIM with low-precision units and hybrid numerical formats (4-bit weights and KV cache, 8-bit activations and attention scores). \sys differs in that (i)~it targets ternary weights and replaces the multiply in the projection datapath with table selection, and (ii)~it moves the activation-dependent part of the projection out of the banks. Other works address speculative decoding~\cite{li2024specpim}, post-Transformer models~\cite{kim2025pimba}, CXL- and DIMM-based capacity scaling~\cite{gu2025cent,liu2025ndpdimm}, scheduling~\cite{lee2025paise}, and long-context KV traffic~\cite{kwon2024lolpim,liu2025l3,pan2025instattention} in PIM systems; these are orthogonal to the ternary projection datapath.

\head{LUT-based processing in memory.} pLUTo~\cite{ferreira2022pluto} performs LUT queries using DRAM's analog operation. PIM-DL~\cite{li2024pimdl} replaces projections with centroid-based LUTs in DRAM-PIM. LoCaLUT~\cite{hong2026localut} and PIMPAL~\cite{jang2025pimpal} accelerate LUT-based arithmetic in DRAM-PIM. PALUTE~\cite{tian2026palute} stores weights, LUTs, and the KV cache in monolithic-3D DRAM for 4-bit weights and activations. \sys targets ternary weights, for which a four-entry table per activation pair suffices and can be generated once outside the DRAM chips, and places attention next to the KV cache in commodity-style 2D DRAM.

\head{Analog and ROM-based compute-in-memory for low-bit LLMs.} Analog compute-in-memory designs compute dot products with the electrical properties of resistive, phase-change, or capacitive memory cells~\cite{shafiee2016isaac,chi2016prime,legallo2023pcmchip,ambrogio2023analogai}. For LLMs, PIM-LLM~\cite{malekar2025pimllm} executes the projections of 1-bit LLMs in analog crossbars and attention in digital systolic arrays, B{\"u}chel et al.~\cite{buchel2025moe3d} map the experts of mixture-of-experts LLMs onto the tiers of 3D analog in-memory computing hardware, and Leroux et al.~\cite{leroux2025attention} compute attention in gain-cell arrays that store the KV cache. Because analog computation is noisy, LLMs need hardware-aware training to retain their accuracy on such hardware~\cite{buchel2025afm}. Ternary compute-in-memory arrays compute dot products inside dedicated memory arrays, for ternary DNNs~\cite{jain2020timdnn,zhu2022fat} and ternary LLMs~\cite{malhotra2025retern}. ROM-based compute-in-memory designs store the weights in ROM, which is denser than SRAM, so that a large model fits on chip: YOLoC~\cite{chen2022yoloc} and 3D-METRO~\cite{chen2025metro} for DNNs and Transformers, ROMA~\cite{wang2025roma} for the quantized base model of an LLM, with LoRA adapters and the KV cache in SRAM, and BitROM~\cite{zhang2026bitrom} and TOM~\cite{guan2026tom} for ternary LLMs. ROM fixes the base model at fabrication time. In contrast to these designs, \sys keeps the weights in ordinary DRAM cells, so it can load any model that fits, and computes digitally, without analog-to-digital conversion. MVDRAM~\cite{kubo2025mvdram} also keeps the weights in DRAM and computes the matrix--vector multiplications of 2- and 4-bit LLMs with the cells of unmodified DRAM, but not attention. Other processing-using-DRAM designs pack consecutive projections to use more of the DRAM's parallelism during LLM decoding~\cite{xu2026indram}, modify the sense amplifiers to accelerate matrix--vector multiplications~\cite{he2026page}, or compute matrix multiplications in off-the-shelf DRAM~\cite{wolftson2026commodimm}; none of them targets ternary weights.

\head{KV-cache compression.} KIVI~\cite{liu2024kivi} and OSCAR~\cite{oscar2026kv} quantize the KV cache of LLMs to 2 bits. These techniques are complementary to \sys (\secref{sec:discussion}).

\section{Conclusion}
\label{sec:conclusion}

We propose \sys, a hierarchical processing-near-memory architecture on a DDR5 DIMM that accelerates batch-size-one decoding of ternary LLMs. \sys builds on the observation that a ternary projection splits into a small activation-dependent part that all banks share and a large, multiplier-free weight-dependent part: bank-level processing engines execute the weight-dependent part and attention next to the stored weights and KV cache, and one DIMM-level processing engine executes the activation-dependent part once; a head-to-bank mapping co-locates the projection outputs with the KV cache, and a pipelined schedule overlaps the two levels. Our evaluation across twelve BitNet model configurations and seven context lengths shows that \sys improves decoding throughput by 3.14\x, 3.18\x, and 10.87\x on geometric mean over BitNet.cpp, T-MAC, and llama.cpp on an Apple M2 Ultra at a 128-token KV history, that it exceeds the theoretical upper bound of its own DDR5 rank by 5.1--17.3\x, and that it relieves the pressure on the off-chip memory channel: the remaining decoding time is spent in the processing engines, and the share of the DIMM-level processing engine can be reduced independently of the DRAM chips. To enable further research on memory-centric architectures for low-bit LLMs, we open-source \sys's simulation infrastructure at \url{https://github.com/Jihochau/bitacc_release}.

\begin{acks}
We thank the anonymous reviewers of HPCA 2027 for their feedback. We thank the members of the SAFARI Research Group for their constructive feedback and for providing a stimulating, intellectual, and scientific environment.
\end{acks}

\balance
\bibliographystyle{IEEEtran}
\bibliography{citations}

\clearpage
\nobalance
\appendix
\section{Artifact Appendix}
\label{sec:artifact}

\subsection{Abstract}

Our artifact provides the source code, scripts, and data required to reproduce the performance and energy results of \sys.

\head{Source code, scripts, and data.} We provide 1)~a trace generator that emits the command trace of one decoding iteration of \sys for a given model configuration and KV history, 2)~a Ramulator~2.0-based~\cite{luo2023ramulator2,ramulator2github,bostanci2026cleaning} cycle-level simulator extended with the \sys commands, and 3)~Python scripts to run the experiments, parse the results, compare them with the values reported in this paper, and generate the plots.

\head{Reproducible results.} The artifact supports the reproduction of all results obtained with our simulation infrastructure: \figref{fig:end-to-end-throughput}--\figref{fig:energy_consumption}, \tabref{tab:time_breakdown}, and \tabref{tab:energy_sens}.

\subsection{Artifact Check-List (Meta-Information)}

{\footnotesize
\begin{itemize}[leftmargin=*,itemsep=0.5pt,topsep=2pt]
\item \textbf{Program:} C++ programs; Python~3 scripts.
\item \textbf{Compilation:} C++20 toolchain and CMake $\geq$ 3.14.
\item \textbf{Workloads:} One decoding iteration at batch size one of 12 BitNet b1.58 model configurations (125M--100B) with KV histories of 32--2048 tokens.
\item \textbf{Run-time environment:} Linux or Windows (MinGW); Python $\geq$ 3.10 with \texttt{numpy}, \texttt{pandas}, and \texttt{matplotlib}.
\item \textbf{Hardware:} x86-64 system; one core per simulation, no GPU; up to 3~GB of memory per simulation (100B configuration).
\item \textbf{Metrics:} Decoding throughput, decoding-time breakdown, and energy per token.
\item \textbf{Outputs:} PDF/PNG figures and CSV reports that reproduce \figref{fig:end-to-end-throughput}--\figref{fig:energy_consumption}, \tabref{tab:time_breakdown}, and \tabref{tab:energy_sens}.
\item \textbf{Experiments:} Cycle-level simulation of \sys, its design points, and its hardware configurations.
\item \textbf{How much disk space is required (approximately)?} 1~GB for the results. The command traces are deleted after each simulation; keeping them (\texttt{-{}-keep-traces}) requires approximately 11~GiB.
\item \textbf{How much time is needed to prepare the workflow (approximately)?} 10 minutes.
\item \textbf{How much time is needed to complete the experiments (approximately)?} Seconds for a small configuration, up to about two and a half minutes for a 100B configuration, and about two core-hours for all 372 cases.
\item \textbf{Publicly available:} Yes.
\item \textbf{Code license:} MIT.
\item \textbf{Automation:} Python scripts.
\end{itemize}
}

\subsection{Description}

\head{Key results (R).}
\begin{itemize}[leftmargin=2.4em,itemsep=0pt,topsep=2pt]
\item[(R1)] Decoding throughput of \sys over CPU inference engines (\figref{fig:end-to-end-throughput}).
\item[(R2)] Sensitivity to the context length (\figref{fig:context-history-speedup}).
\item[(R3)] Contribution of operand locality (\figref{fig:memory-time-breakdown} and \figref{fig:locality-distribution}).
\item[(R4)] Decoding-time breakdown (\tabref{tab:time_breakdown}) and sensitivity to the DIMM-level PE (\figref{fig:dimm-sensitivity}).
\item[(R5)] Scaling with bank-level PEs and chips (\figref{fig:bank-pe-scaling}).
\item[(R6)] Energy per token (\figref{fig:energy_consumption} and \tabref{tab:energy_sens}).
\end{itemize}

\head{Experiment workflow (E).}
\begin{itemize}[leftmargin=2.4em,itemsep=0pt,topsep=2pt]
\item[(E1)] Performance and energy evaluation to reproduce R1--R6.
\end{itemize}

\head{How to access.} The source code and scripts are available at \url{https://github.com/Jihochau/bitacc_release}.

\head{Hardware dependencies.} The artifact runs on x86-64 systems. Each simulation uses one core and up to 3~GB of memory; independent simulations can run in parallel.

\head{Software dependencies.}
\begin{enumerate}[leftmargin=*,itemsep=0pt,topsep=2pt]
\item Linux, or Windows with MinGW.
\item CMake 3.14+ and a C++20 toolchain.
\item Python 3.10+ with \texttt{numpy}, \texttt{pandas}, and \texttt{matplotlib}.
\item Git. The first CMake configuration fetches pinned versions of \texttt{yaml-cpp}, \texttt{spdlog}, and \texttt{argparse}.
\end{enumerate}

\head{Workloads.} The artifact requires no trained weights, datasets, or external traces: the command trace of a decoding iteration is determined by the model dimensions (\texttt{config/models.json}) and the KV history. The throughput and energy of the CPU baselines are those published by the BitNet.cpp authors~\cite{wang2025bitnetcpp,wang2024bitnetinfra} and are provided in \texttt{baselines/}.

\subsection{Installation}

\noindent 1.~Obtain the source code.

{\footnotesize
\begin{verbatim}
$ git clone https://github.com/Jihochau/\
bitacc_release.git
$ cd bitacc_release
\end{verbatim}
}

\noindent 2.~Install the Python dependencies.

{\footnotesize
\begin{verbatim}
$ python3 -m pip install -r requirements.txt
\end{verbatim}
}

\noindent 3.~Build the simulator. On Windows with MinGW, add \texttt{-G "MinGW Makefiles"} to the first command.

{\footnotesize
\begin{verbatim}
$ cmake -S ramulator2 -B ramulator2/build \
    -DCMAKE_BUILD_TYPE=Release
$ cmake --build ramulator2/build -j
\end{verbatim}
}

\noindent 4.~Check the installation. The following command generates the trace of a small configuration (125M, KV history of 2 tokens), replays it in the simulator, and compares the result with the bundled reference. The expected final cycle is 529{,}880.

{\footnotesize
\begin{verbatim}
$ python3 generate_trace.py
\end{verbatim}
}

\subsection{Experiment Workflow}

\noindent 1.~Launch the sweep. The launcher runs every configuration of R1--R6 (model configurations, KV histories, design points, DIMM-level PE variants, and numbers of chips and bank-level PEs), \texttt{-{}-jobs} simulations at a time, and skips the configurations that are already complete.

{\footnotesize
\begin{verbatim}
$ nohup python3 scripts/run_sweep.py all \
    --jobs 8 > sweep.log 2>&1 &
\end{verbatim}
}

\noindent A subset can be selected by experiment, model, and KV history. For example, the following command runs the 7B configuration at a 128-token history:

{\footnotesize
\begin{verbatim}
$ python3 scripts/run_sweep.py context \
    --models 7B --kv 128
\end{verbatim}
}

\noindent 2.~Track the progress.

{\footnotesize
\begin{verbatim}
$ python3 scripts/run_sweep.py all --status
\end{verbatim}
}

\noindent 3.~Parse the results and compare them with the values reported in this paper (\texttt{expected/paper/}). The check can be run at any time; it reports configurations that are not yet complete separately.

{\footnotesize
\begin{verbatim}
$ python3 scripts/parse_results.py --check
\end{verbatim}
}

\noindent 4.~Plot.

{\footnotesize
\begin{verbatim}
$ python3 scripts/plot_all_figures.py
\end{verbatim}
}

\noindent Plots are written to \texttt{figures/} and CSV data to \texttt{results/csv/}.

\subsection{Evaluation and Expected Results}

Simulation is deterministic: the cycle counts match the paper exactly. The decoding latency of a configuration is its final cycle multiplied by the 0.625-ns period of the memory controller clock, and the decoding throughput is the reciprocal of the latency. For example, the final cycle of 8{,}582{,}507 for the 7B configuration at a 128-token history corresponds to 5.36~ms per token, \ie 186.4~tokens/s.

\noindent\textbf{(R1) Decoding throughput.} Plot \texttt{end\_to\_end\_throughput} reproduces \figref{fig:end-to-end-throughput}. \sys improves throughput over BitNet.cpp by 3.14\x on geometric mean.

\noindent\textbf{(R2) Context length.} Plot \texttt{context\_sensitivity} reproduces \figref{fig:context-history-speedup}. The geometric-mean speedup decreases from 3.77\x at a 32-token history to 1.69\x at a 2048-token history.

\noindent\textbf{(R3) Operand locality.} Plots \texttt{locality\_breakdown} and \texttt{locality\_distribution} reproduce \figref{fig:memory-time-breakdown} and \figref{fig:locality-distribution}. \sys is the fastest of the four design points in every configuration.

\noindent\textbf{(R4) Decoding-time breakdown and DIMM-level PE.} \texttt{results/csv/time\_breakdown.csv} reports the values of \tabref{tab:time_breakdown}, and plot \texttt{dimm\_sensitivity} reproduces \figref{fig:dimm-sensitivity}. A 4\x faster DIMM-level PE improves throughput by 1.42\x on geometric mean at a 128-token history.

\noindent\textbf{(R5) Scaling.} Plot \texttt{scaling} reproduces \figref{fig:bank-pe-scaling}. Scaling from one to eight chips improves throughput by 3.85\x on geometric mean, and scaling from 4 to 32 bank-level PEs per chip by 3.35\x.

\noindent\textbf{(R6) Energy.} Plot \texttt{energy\_per\_token} reproduces \figref{fig:energy_consumption}, and \texttt{results/csv/energy\_sensitivity.csv} reports the values of \tabref{tab:energy_sens}. \sys reduces energy per token over BitNet.cpp by 4.27\x, 7.48\x, and 7.77\x for the 700M, 7B, and 70B configurations.

\subsection{Experiment Customization}

The scripts support the customization of 1)~the model configuration (\texttt{-{}-models-file}; the generator derives the layer addresses, the weight and KV-cache rows, and a DDR5 organization with sufficient capacity from the model dimensions), 2)~the KV history, 3)~the hardware parameters (\eg number of chips, number of active bank-level PEs, PE clock frequencies; \texttt{-{}-config}), and 4)~the number of concurrent simulations. Details are provided in the artifact's \texttt{README.md}.

\end{document}